\documentclass[aps,prx,twocolumn,superscriptaddress,nobalancelastpage]{revtex4-2}

\usepackage{newtxtext}
\usepackage{lipsum}
\usepackage{comment}
\usepackage{amsmath}
\usepackage{amssymb}
\usepackage{mathtools}
\usepackage{graphicx}
\usepackage{xcolor}
\usepackage{bm}
\usepackage{mathrsfs}
\usepackage{colortbl}
\usepackage[version=4]{mhchem}
\usepackage[hidelinks]{hyperref}

\definecolor{electric_red}{HTML}{B82850}
\definecolor{tsuyukusa}{HTML}{239DDA}
\definecolor{copenhagen_blue}{HTML}{1B4A8B}

\hypersetup{
  colorlinks   = true, 
  urlcolor     = tsuyukusa, 
  linkcolor    = electric_red, 
  citecolor   = copenhagen_blue 
}

\def\innerprod#1#2{\langle#1, #2\rangle}
\def\norm#1{\|#1\|}

\begin{document}

\title{Thermodynamic bounds on acceleration of self-averaging in Markov jump processes}

\author{Yoh Maekawa}
\email{yoh.maekawa@ubi.s.u-tokyo.ac.jp}
\affiliation{Department of Physics, Graduate School of Science, The University of Tokyo, 7-3-1 Hongo, Bunkyo-ku, Tokyo 113-0033, Japan}

\author{Sosuke Ito}
\affiliation{Department of Physics, Graduate School of Science, The University of Tokyo, 7-3-1 Hongo, Bunkyo-ku, Tokyo 113-0033, Japan}
\affiliation{Universal Biology Institute, Graduate School of Science, The University of Tokyo, 7-3-1 Hongo, Bunkyo-ku, Tokyo 113-0033, Japan}

\date{\today}

\begin{abstract}
    We discuss thermodynamic trade-off relations between the acceleration of self-averaging and its thermodynamic cost in Markov jump processes.
    In fluctuating systems, the correlation time of an observable quantifies how fast its time average converges to the ensemble average, a phenomenon known as self-averaging.
    Breaking detailed balance can accelerate self-averaging, but its thermodynamic cost in Markov jump processes has remained unclear.
    In this paper, we derive a variational formula for the correlation time in Markov jump processes, which holds without requiring detailed balance or diagonalizability of the rate matrix.
    Using this formula, we show that breaking detailed balance never increases the correlation time of any observable compared with a reference equilibrium system that has the same steady-state distribution and the same diffusivity for every observable.
    We further show that any strict acceleration requires positive entropy production, which is a standard measure of thermodynamic cost.
    The reduction of correlation time is bounded from above by the entropy production over the correlation time multiplied by a kinetic coefficient determined solely by the reference equilibrium system.
    Finally, we derive a lower bound on the entropy production rate that can be estimated from experimentally accessible fluctuations of observables in the long-time limit.
\end{abstract}

\maketitle

\section{Introduction}
\label{sec:introduction}
In fluctuating systems, observables take random values that change from moment to moment, even when the system is in a steady state and their ensemble averages remain constant.
For example, the position of a Brownian particle trapped in a potential fluctuates with each measurement, although its mean position does not change in time~\cite{ciliberto2017experiments}.
As another example, in concentration sensing by cells, while the probability that a receptor is occupied by a ligand is constant, ligands stochastically bind to and unbind from the receptor~\cite{berg1977physics, endres2009maximum}.
One way to characterize such fluctuations is to measure the autocorrelation function of observables~\cite{vankampen2007stochastic}.

In ergodic systems, the long-time average of an observable converges to its ensemble average in the mean-square sense~\cite{komorowski2012fluctuations}.
We refer to this universal phenomenon as the self-averaging of the observable.
The self-averaging can be characterized by the decay of the autocorrelation function of the observable.
Therefore, the typical timescale of self-averaging is quantified by the integrated correlation time of the observable, which is defined as the time integral of the normalized autocorrelation function~\cite{kaiser2017acceleration}.
Hereafter, we simply refer to the integrated correlation time as the correlation time.

The properties of the correlation time have been well studied in equilibrium systems, where the detailed balance condition holds and the stochastic process is time-reversible~\cite{huang2023variational}.
For example, the maximum correlation time over all observables, which corresponds to the slowest mode of self-averaging, is given by the inverse of the spectral gap of the generator~\cite{frigessi1992optimal, krauth2021event}.
Furthermore, for reversible overdamped Langevin systems, there is a trade-off between the correlation time and the short-time fluctuations of the observable: the correlation time is bounded from below by the ratio of the variance of the observable to its diffusivity~\cite{dechant2023thermodynamic}.
That is, in equilibrium systems, the speed of self-averaging is limited by the short-time fluctuations of the observable.

\begin{figure}
    \centering
    \includegraphics[width=\linewidth]{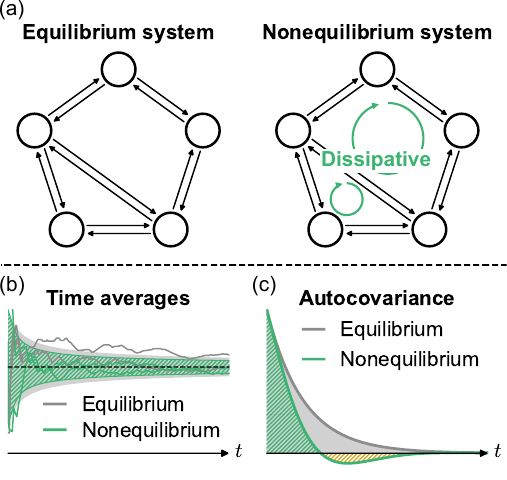}
    \caption{
    (a) Schematic of Markov jump processes for an equilibrium system and a nonequilibrium system. 
    In the equilibrium system,  the forward and backward probability currents balance on each edge (detailed balance).
    In the nonequilibrium system, irreversible currents (green arrows) break detailed balance and generate dissipation. Both systems share the same steady-state distribution.
    (b) Acceleration of self-averaging. Running time averages of an observable along two sample trajectories for each of the equilibrium (gray) and nonequilibrium (green) systems. The bands indicate the standard deviation of the time average around the ensemble average (dashed line).
    The time average converges to the ensemble average faster in the nonequilibrium system than in the equilibrium system.
    (c) Reduction of the integrated correlation time. The signed area under the normalized autocovariance, which gives the integrated correlation time, is reduced by breaking detailed balance.
    }
    \label{fig:concept}
\end{figure}

In contrast, in nonequilibrium systems where the detailed balance condition is broken [Fig.~\ref{fig:concept}(a)], this trade-off between the correlation time and the short-time fluctuations can be violated, and self-averaging can be accelerated~\cite{huang2023variational}, as illustrated in
Figs.~\ref{fig:concept}(b) and \ref{fig:concept}(c).
Such acceleration, in the sense of faster convergence to the ensemble average, has been studied for diffusion processes~\cite{hwang1993accelerating, hwang2005accelerating, lelievre2013optimal, rey2015irreversible, ohzeki2015langevin, duncan2016variance, coghi2021role, dechant2023thermodynamic}, Markov chains~\cite{chen2013accelerating, kaiser2017acceleration}, and Markov chain Monte Carlo methods~\cite{diaconis2000analysis, suwa2010markov, turitsyn2011irreversible, ichiki2013violation}.
From a physical viewpoint, an important point is that this acceleration can be achieved by applying irreversible currents to the system while keeping both the steady-state distribution and the diffusivity of every observable unchanged~\cite{hwang1993accelerating, chen2013accelerating, rey2015irreversible, duncan2016variance, kaiser2017acceleration}.
From a thermodynamic perspective, such irreversible currents inevitably generate dissipation~\cite{seifert2012stochastic}.

In nonequilibrium thermodynamics, dissipation is typically quantified by the entropy production or the entropy production rate (EPR)~\cite{seifert2012stochastic, peliti2021stochastic, shiraishi2023introduction}.
One of the central goals in contemporary nonequilibrium thermodynamics is the derivation of trade-off relations between the EPR and the functionality of a system.
In this context, the EPR is regarded as a thermodynamic cost that the system must pay, and a trade-off relation typically gives a lower bound on the cost required to achieve a given functionality.
Trade-off relations have been studied between dissipation and various quantities, including the precision of currents~\cite{barato2015thermodynamic, gingrich2016dissipation, pietzonka2016universal, horowitz2017proof, hasegawa2019fluctuation, horowitz2020thermodynamic}, the speed of distribution transformations~\cite{aurell2011optimal, shiraishi2018speed, ito2018stochastic, ito2020stochastic, vo2020unified, nakazato2021geometrical, dechant2022minimum, van2023thermodynamic}, the coherence of oscillations~\cite{cao2015free, oberreiter2019subharmonic, oberreiter2022universal, santolin2025dissipation, nagayama2025duality, nagayama2026oscillatory}, the relaxation spectrum~\cite{kolchinsky2024thermodynamic}, and the integrated antisymmetric covariances~\cite{aslyamov2026integrated}.
Furthermore, in overdamped Langevin systems, Dechant \textit{et al.} showed that accelerating self-averaging by breaking detailed balance necessarily entails a positive EPR~\cite{dechant2023thermodynamic}.
This result was later extended to finite times and arbitrary initial conditions~\cite{dieball2025thermodynamic}, and related bounds on correlations have also been derived for Markov jump processes~\cite{stutzer2026stochastic}.

However, the thermodynamic aspects of the acceleration of self-averaging in Markov jump processes remain unclear.
In particular, a trade-off relation between the EPR and the reduction in the correlation time caused by breaking detailed balance has not yet been obtained.
Since many fluctuating systems, such as molecular motors and receptors, have discrete states~\cite{mehta2012energetic, barato2013information, morton1999free}, it is important to study self-averaging in discrete systems.
We emphasize that the extension to Markov jump processes is not trivial.
This is because Markov jump processes have no separate quantity that measures the magnitude of diffusion, such as the diffusion coefficient in Langevin systems.
Technically, unlike in overdamped Langevin systems, the EPR in Markov jump processes is not a quadratic function of the irreversible currents~\cite{yoshimura2023housekeeping}, which makes it difficult to relate the correlation time to the EPR.

The contributions of this paper are as follows.
First, we derive a variational formula for the correlation time in general Markov jump processes.
This formula holds even when the detailed balance condition is broken or the rate matrix is not diagonalizable.
Second, we derive spectral bounds on the correlation time, which relate the slowest timescale of self-averaging to the eigenvalues of the backward Kolmogorov matrix (transpose of the rate matrix) and its self-adjoint part.
Third, based on the variational formula, we explain the acceleration of self-averaging by breaking detailed balance.
More precisely, we show that the correlation time of any observable does not exceed that in a reference equilibrium system under the following two conditions: the steady-state distribution and the diffusivity of every observable are fixed.
In particular, when the backward Kolmogorov matrix is normal, the reduction in the correlation time is caused by oscillatory modes.
Fourth, we derive trade-off relations between the reduction in the correlation time and the EPR.
Fifth, from the variational formula, we derive an asymptotic lower bound on the EPR, which can be used to estimate the EPR from measurable fluctuations of observables.
This result is complementary to thermodynamic inference based on thermodynamic uncertainty relations~\cite{li2019quantifying, manikandan2020inferring, van2020entropy, otsubo2020estimating}.
We analytically illustrate these results using a unicyclic four-state model.

This paper is organized as follows.
In Sec.~\ref{sec:self-averaging}, we formulate self-averaging in Markov jump processes and define the correlation time.
We also provide a matrix representation of the correlation time and review its properties in equilibrium systems.
In Sec.~\ref{sec:main_results}, we present our main results.
We first derive the variational formula for the correlation time in Sec.~\ref{subsec:variational_formula}.
In Sec.~\ref{subsec:connection_eigenvalues}, we derive inequalities relating the spectrum and the correlation time.
In Sec.~\ref{subsec:acceleration_self}, we show that breaking detailed balance can accelerate self-averaging, and that this acceleration stems from oscillatory modes when the backward Kolmogorov matrix is normal.
In Sec.~\ref{subsec:thermodynamic_bounds}, we derive thermodynamic bounds on the acceleration of self-averaging and a thermodynamic lower bound on the correlation time, from which we obtain an estimator of the EPR.
In Sec.~\ref{sec:example}, we illustrate these results using a unicyclic four-state model.
In Sec.~\ref{sec:discussion}, we summarize our results and discuss future directions.
Proofs and detailed calculations are given in the Appendices.

\section{Self-averaging processes}
\label{sec:self-averaging}
\subsection{Markov jump processes}
\label{subsec:markov_jump}
In this section, we formulate Markov jump processes, the steady-state distribution, and the detailed balance condition.
The vector spaces of $d$-dimensional complex and real column vectors are denoted by $\mathbb{C}^d$ and $\mathbb{R}^d$, respectively.
The spaces of complex and real matrices of size $d_1\times d_2$ are denoted by $\mathbb{C}^{d_1\times d_2}$ and $\mathbb{R}^{d_1\times d_2}$, respectively.

Let us consider a Markov jump process on a system with $N$ states, labeled by indices $\{1, \ldots, N\}$.
Let $R^{(\nu)}_{ij}$ denote the transition rate from the $j$-th state to the $i$-th state associated with a bath $\nu$.
For $i\neq j$, we require $R^{(\nu)}_{ij} \geq 0$, and the diagonal elements are defined as $R^{(\nu)}_{ii} = -\sum_{j: j \neq i}R^{(\nu)}_{ji}$ to ensure probability conservation for each bath $\nu$.
We define the rate matrix $R^{(\nu)}\in\mathbb{R}^{N\times N}$ for each bath with components $[R^{(\nu)}]_{ij} \coloneqq R^{(\nu)}_{ij}$. 
The total rate matrix is given by $R \coloneqq \sum_\nu R^{(\nu)}$, whose components $R_{ij} \coloneqq \sum_\nu R^{(\nu)}_{ij}$ satisfy the required conditions for transition rates.

Throughout this paper, we assume that the system is in a steady state.
A probability distribution $\bm{\pi} = (\pi_1,\ldots, \pi_N)^\top$ is called a steady-state distribution if it satisfies $R\bm{\pi} = \bm{0}$, where $\bm{0}$ denotes the zero vector.
Hereafter, we assume that the rate matrix is irreducible, and thus the system  has a unique steady-state distribution.

A steady-state distribution is called an equilibrium distribution if it satisfies the detailed balance condition: $R^{(\nu)}_{ij}\pi_j = R^{(\nu)}_{ji}\pi_i$ for all $i, j$, and $\nu$.
By definition, any equilibrium distribution is a steady-state distribution, but the converse is not generally true.
When the rate matrix has a steady-state distribution satisfying the detailed balance condition, we write it as $\bm{p}^\mathrm{eq} \coloneqq (p^\mathrm{eq}_1,\ldots, p^\mathrm{eq}_N)^\top$ to emphasize that it is an equilibrium distribution.
In addition, we refer to a system that has an equilibrium distribution as an equilibrium system.

\subsection{Correlation times}
\label{subsec:correlation_times}
In this section, we define the correlation time.

Self-averaging in a stationary Markov jump process is formalized as follows.
Let us introduce a vector $\bm{\chi} = (\chi_1, \ldots, \chi_N)^\top \in\mathbb{R}^N$ as an observable, where each component $\chi_i$ represents the value associated with the $i$-th state.
Let $i(t)\in\{1, \ldots, N\}$ denote the state at time $t$ of a Markov chain Monte Carlo process initialized at $t=0$ with a state sampled from the steady-state distribution $\bm{\pi}$.
We define the empirical time average of the observable over a time interval of duration $\tau > 0$ as $\bar{\chi}_\tau \coloneqq \int_0^\tau dt\,\chi_{i(t)}/\tau$.
Note that this time average also fluctuates.
However, in the long-time limit, the time average converges to the ensemble average $\sum_{i=1}^N \chi_i\pi_i$ in the mean-square sense. Specifically, since the expectation value of $\bar{\chi}_\tau$ equals $\sum_{i=1}^N \chi_i\pi_i$ for any $\tau > 0$, this convergence is expressed by $\lim_{\tau\to\infty}\mathrm{Var}(\bar{\chi}_\tau) = 0$, where $\mathrm{Var}$ denotes the variance defined with respect to the distribution of trajectories when the initial state at time $t=0$ is distributed according to $\bm{\pi}$.
This convergence is referred to as the self-averaging of the observable $\bm{\chi}$.

The timescale of the self-averaging process is characterized by the correlation time of the observable.
For any non-constant observable $\bm{\chi} \in \mathbb{R}^N$ (so that its variance is positive), the correlation time is defined by the following integral:
\begin{align}
    \tau_\mathrm{st}(\bm{\chi}) \coloneqq \frac{\int^\infty_0 dt \, \mathrm{Cov}(\bm{\chi}, t; \bm{\chi}, 0)}{\mathrm{Var}_\mathrm{st}(\bm{\chi})}, \label{eq:correlation_time}
\end{align}
where $\mathrm{Var}_\mathrm{st}(\bm{\chi}) := \sum_{i=1}^N \chi_i^2 \pi_i - (\sum_{i=1}^N \chi_i \pi_i)^2$ is the variance of $\bm{\chi}$ in the steady state, and $\mathrm{Cov}(\bm{\chi}, t; \bm{\chi}, 0)$ is the autocovariance between times $t$ and $0$ when the initial state at $t=0$ is sampled from the steady-state distribution $\bm{\pi}$.
We note that $\tau_\mathrm{st}(\bm{\chi})$ is invariant under the affine transformation $\bm{\chi} \mapsto a\bm{\chi} + b\bm{1}$ for any non-zero $a \in\mathbb{R}$ and $b\in\mathbb{R}$, where $\bm{1}\coloneqq (1,\ldots, 1)^\top$ is the vector whose components are all $1$.
The correlation time describes the asymptotic behavior of the variance of the time average~\cite{huang2023variational, kaiser2017acceleration}:
\begin{align}
    \lim_{\tau\to\infty}\tau \mathrm{Var}(\bar{\chi}_\tau) = 2\tau_\mathrm{st}(\bm{\chi})\mathrm{Var}_\mathrm{st}(\bm{\chi}). \label{eq:asymptotic_behavior} 
\end{align}
The correlation time quantifies the integrated autocovariance and determines the asymptotic variance of the time average. In general, it need not coincide with the decay timescale of the autocovariance, particularly when oscillatory correlations are present.

\subsection{Matrix representations of correlation times}
\label{subsec:matrix_representation}
In this section, we provide a matrix representation of the correlation time based on the rate matrix. 
For notational simplicity, we frequently use the backward Kolmogorov matrix $L \coloneqq R^\top$ rather than $R$ itself.

First, we define an inner product between vectors $\bm{x}, \bm{y}\in\mathbb{C}^N$ induced by the steady-state distribution $\bm{\pi}$ as $\innerprod{\bm{x}}{\bm{y}}_{\bm{\pi}} \coloneqq \bm{x}^\dag\Pi(\bm{\pi})\bm{y}$, where $\bm{x}^\dag$ is the Hermitian conjugate of $\bm{x}$, and $\Pi(\bm{\pi}) \coloneqq \mathrm{diag}(\pi_1,\ldots, \pi_N)$ is a diagonal matrix.
To ensure the positive definiteness of $\Pi(\bm{\pi})$, we always assume that the steady-state distribution $\bm{\pi}$ has full support (i.e., $\pi_i > 0$ for all $i$).
Associated with this inner product, we also define the induced norm of a vector $\bm{x}\in\mathbb{C}^N$ as $\norm{\bm{x}}_{\bm{\pi}} \coloneqq (\innerprod{\bm{x}}{\bm{x}}_{\bm{\pi}})^{1/2}$.

Next, we rewrite the correlation time in matrix form.
We assume that the observable is shifted to satisfy $\bm{\pi}^\top\bm{\chi} = 0$, which does not alter the value of $\tau_\mathrm{st}(\bm{\chi})$.
Under this assumption, the variance simplifies to $\mathrm{Var}_\mathrm{st}(\bm{\chi}) = \norm{\bm{\chi}}^2_{\bm{\pi}}$, and the autocovariance is expressed as $\mathrm{Cov}(\bm{\chi}, t; \bm{\chi}, 0) = \innerprod{\bm{\chi}}{e^{tL}\bm{\chi}}_{\bm{\pi}}$. 
Because we assume $\bm{\pi}^\top\bm{\chi} = 0$, the time integration yields $\int^\infty_0 dt \, \innerprod{\bm{\chi}}{e^{tL}\bm{\chi}}_{\bm{\pi}} = \innerprod{\bm{\chi}}{-L^+\bm{\chi}}_{\bm{\pi}}$, where $L^+$ denotes the Drazin inverse~\cite{campbell2009generalized} of $L$ that satisfies $L^+L=L L^+$, $L^+LL^+=L^+$ and $LL^+L=L$. Here, we used the integral representation of the Drazin inverse $L^+ = -\int^{\infty}_0 dt (e^{Lt}-\boldsymbol{1} \boldsymbol{\pi}^{\top} )$. 
Consequently, we arrive at the following matrix expression for the correlation time:
\begin{align}
    \tau_\mathrm{st}(\bm{\chi}) = \frac{\innerprod{\bm{\chi}}{-L^+\bm{\chi}}_{\bm{\pi}}}{\norm{\bm{\chi}}^2_{\bm{\pi}}}. \label{eq:matrix_representation} 
\end{align}

The non-negativity of the correlation time is guaranteed by the inequality $\innerprod{\bm{x}}{-L^+\bm{x}}_{\bm{\pi}} \geq 0$ for any vector $\bm{x}\in\mathbb{R}^N$.
This property is a consequence of the fact that $\innerprod{\bm{x}}{-L\bm{x}}_{\bm{\pi}} \geq 0$ holds for any vector $\bm{x}\in\mathbb{R}^N$.
Note that the equality $\innerprod{\bm{x}}{-L^+\bm{x}}_{\bm{\pi}} = 0$ holds if and only if $\bm{x} \propto \bm{1}$ (and $\innerprod{\bm{x}}{-L\bm{x}}_{\bm{\pi}} = 0$ holds if and only if $\bm{x} \propto \bm{1}$).
We provide the proof of these inequalities in Appendix~\ref{app:proof_non-negativity}.

To conclude this section, we briefly discuss the relationship between the eigenvalues of the rate matrix and the correlation time.
Here, we assume that $R$ is diagonalizable, and since $R$ and $L$ share the same eigenvalues, we focus on the eigendecomposition of $L$.
Let $(\lambda_1, \ldots, \lambda_N)$ be the eigenvalues of $L$, and let $\bm{u}_i, \bm{v}_i \in\mathbb{C}^{N}$ be the associated left and right eigenvectors, respectively (i.e., $\bm{u}^\dag_i L = \lambda_i\bm{u}^\dag_i$ and $L\bm{v}_i = \lambda_i\bm{v}_i$). 
Employing the biorthogonality condition $\bm{u}^\dag_i\bm{v}_j = \delta_{ij}$ allows us to express $L = \sum^N_{i=1}\lambda_i\bm{v}_i\bm{u}^\dag_i$.
Specifically for the steady state ($i=1$), we have $\lambda_1 = 0$ and identify $\bm{u}_1 = \bm{\pi}$ and $\bm{v}_1 = \bm{1}$.
Because we assume a unique steady-state distribution, the zero eigenvalue is non-degenerate, and $\mathrm{Re}(\lambda_i) < 0$ for all $i\in\{2, \ldots, N\}$ due to the Perron–Frobenius theorem.
The Drazin inverse of $L$ is explicitly given by $L^+ = \sum^N_{i=2}\lambda^{-1}_i\bm{v}_i\bm{u}^\dag_i$~\cite{campbell2009generalized}.
Substituting this representation into Eq.~\eqref{eq:matrix_representation} yields
\begin{align}
    \tau_\mathrm{st}(\bm{\chi}) =- \frac{1}{\norm{\bm{\chi}}^2_{\bm{\pi}}}\sum^N_{i=2}\frac{\innerprod{\bm{\chi}}{\bm{v}_i}_{\bm{\pi}}\innerprod{\Pi(\bm{\pi})^{-1}\bm{u}_i}{\bm{\chi}}_{\bm{\pi}}}{\lambda_i}.
\end{align}
This expression may provide some physical intuition: the correlation time is a sum of modal contributions involving the inverse eigenvalues $1/\lambda_i$. 
The magnitude of each mode's contribution is determined by the overlap between the observable $\bm{\chi}$ and the corresponding left and right eigenvectors. 
While these weights can be complicated in general nonequilibrium systems, equilibrium systems exhibit a clearer relationship between the eigenvalues and the correlation time.
We will explore this property in equilibrium systems.

\subsection{Correlation times in equilibrium systems}
\label{subsec:correlation_times_equilibrium}

In this section, we investigate the correlation time in equilibrium systems. The detailed balance condition, which is an equilibrium condition satisfying $\Pi(\bm{p}^{\rm eq})(R^{(\nu)})^\top=R^{(\nu)} \Pi(\bm{p}^{\rm eq})$ for all $\nu$, guarantees the self-adjointness of the backward Kolmogorov matrix, which in turn relates the correlation time to the eigenvalues of the rate matrix.

The self-adjointness of the backward Kolmogorov matrix $L$ is formalized as follows. 
Let $A^*$ be the adjoint of a matrix $A\in\mathbb{C}^{N\times N}$ with respect to the inner product $\langle \cdot, \cdot \rangle_{\bm{\pi}}$, given by $A^* = \Pi(\bm{\pi})^{-1}A^\dag\Pi(\bm{\pi})$, where $A^\dag$ is the Hermitian conjugate of $A$. 
If $A$ is real, this reduces to $A^* = \Pi(\bm{\pi})^{-1}A^\top\Pi(\bm{\pi})$. 
Consequently, the steady-state distribution satisfies the detailed balance condition if and only if $(R^{(\nu)})^\top$ is self-adjoint with respect to the inner product $\langle \cdot, \cdot \rangle_{\bm{\pi}}$ for all $\nu$; that is, $((R^{(\nu)})^\top)^* = (R^{(\nu)})^\top$ for all $\nu$. 
It directly follows that the self-adjointness of $L = \sum_\nu (R^{(\nu)})^\top$ (i.e., $L^* = L$) is a necessary condition for the rate matrix to possess an equilibrium distribution $\bm{\pi}=\bm{p}^{\rm eq}$.
The converse is not generally true; the self-adjointness of $L$ does not imply that the system satisfies detailed balance.
 
For an equilibrium system, there is a clear relationship between the eigenvalues of the rate matrix and the correlation time.
Since $L$ is self-adjoint, all its eigenvalues are real and can be arranged in descending order as $0 = \lambda_1 > \lambda_2 \geq \lambda_3 \geq\cdots \geq \lambda_N$.
Additionally, we can choose right eigenvectors of $L$ to be orthonormal
with respect to the inner product $\langle\cdot,\cdot\rangle_{\bm p^\mathrm{eq}}$.
The corresponding biorthogonal left eigenvectors then satisfy
$\bm u_i = \Pi(\bm{p}^\mathrm{eq})\bm v_i$. Therefore, we have the following expression for the correlation time $\tau_\mathrm{st}(\bm{\chi}) =\tau_\mathrm{eq}(\bm{\chi}) $:
\begin{align}
    \tau_\mathrm{eq}(\bm{\chi}) = -\sum^N_{i = 2}\frac{|\bm{u}^\dag_i\bm{\chi}|^2}{\lambda_i\norm{\bm{\chi}}^2_{\bm{p}^\mathrm{eq}}}. \label{eq:correlation_equilibrium}
\end{align}
Here, the subscript ``$\mathrm{st}$'' is replaced with ``$\mathrm{eq}$'' to emphasize that the system is in equilibrium.
This equality states that the correlation time is a weighted superposition of the relaxation times $1/(-\lambda_i)$ associated with individual eigenmodes. 

The maximum correlation time, which corresponds to the timescale of the slowest self-averaging process, is related to the spectral gap $|\lambda_1-\lambda_2|=-\lambda_2$ of the rate matrix:
\begin{align}
    - \frac{1}{\lambda_2}=\sup_{\bm{\chi}\in\mathbb{R}^N|\bm{\chi} \neq \bm{0}}\tau_\mathrm{eq}(\bm{\chi}) \: \: {\rm subject}\: {\rm to}\:  \:\bm{\pi}^\top\bm{\chi} = 0, \label{eq:slowest_correlation}
\end{align}
The supremum is attained when $\bm{\chi} \propto \bm{v}_2$.

On the other hand, for a general nonequilibrium system where $L$ is not necessarily self-adjoint, it is non-trivial to derive physically interpretable equalities from the matrix representation of the correlation time [Eq.~\eqref{eq:matrix_representation}].
For example, the derivation of Eq.~\eqref{eq:slowest_correlation} implicitly requires the orthogonality of the eigenvectors of $L$, which need not hold in such nonequilibrium systems.

\section{Main results}
\label{sec:main_results}

\subsection{Variational formula}
\label{subsec:variational_formula}
We present the variational formula for the correlation time in nonequilibrium systems, which acts as the starting point for the subsequent results.
Before stating the result, we formally decompose the backward Kolmogorov matrix $L$ as $L = L_\mathrm{s} + L_\mathrm{a}$, where $L_\mathrm{s} \coloneqq (L + L^*)/2$ is the self-adjoint component and $L_\mathrm{a} \coloneqq (L - L^*)/2$ is the skew-adjoint component with respect to the inner product $\langle \cdot, \cdot \rangle_{\bm{\pi}}$.
Note that $L^*_\mathrm{s} = L_\mathrm{s}$ and $L^*_\mathrm{a} = -L_\mathrm{a}$ by definition.
If the steady-state distribution satisfies the detailed balance condition, then $L_\mathrm{a} = O$ holds since $L^* = L$, where $O$ denotes the zero matrix.

The correlation time is given by the following variational formula:
\begin{align}
    \tau_\mathrm{st}(\bm{\chi}) = \sup_{\bm{\phi}\in{H}\setminus\{\bm{0}\}}
    \inf_{\bm{\psi}\in{H}\setminus\{\bm{0}\}}
    \left\{
    \frac{
    \frac{\innerprod{\bm{\chi}}{\bm{\phi}}^2_{\bm{\pi}}}{\norm{\bm{\chi}}^2_{\bm{\pi}}}}
    {
    \innerprod{\bm{\phi}}{-L_\mathrm{s}\bm{\phi}}_{\bm{\pi}}
    + 
    \frac{\innerprod{\bm{\psi}}{L_\mathrm{a}\bm{\phi}}^2_{\bm{\pi}}}{\innerprod{\bm{\psi}}{-L_\mathrm{s}\bm{\psi}}_{\bm{\pi}}}
    }
    \right\}, \label{eq:variational_formula}
\end{align}
where ${H} \coloneqq \{\bm{x} \in \mathbb{R}^N \mid \bm{\pi}^\top \bm{x} = 0\}$ is the subspace of vectors with zero mean with respect to the steady-state distribution.
Since the variational expression is invariant under the constant shifts $\bm{\phi}\mapsto\bm{\phi}+b\bm{1}$ and $\bm{\psi}\mapsto\bm{\psi}+b'\bm{1}$ for any $b\in\mathbb{R}$ and $ b'\in\mathbb{R}$, the optimization can be restricted to vectors with zero mean without loss of generality.
The zero vector is excluded to ensure that the denominators in the variational formula are nonzero.
This formula is the discrete counterpart of the variational formula derived in Ref.~\cite{dechant2023thermodynamic}.
We should note that this formula remains valid even when $L$ is non-diagonalizable.
The proof is provided in Appendix~\ref{app:proof_variational}.

The variational formula can be rewritten in the following way to make its physical meaning clearer.
The squared norm $\norm{\bm{\chi}}^2_{\bm{\pi}}$ equals the variance $\mathrm{Var}_\mathrm{st}(\bm{\chi})$, and $\innerprod{\bm{\chi}}{\bm{\phi}}_{\bm{\pi}}$ represents the covariance $\mathrm{Cov}_\mathrm{st}(\bm{\chi}, \bm{\phi}):= \sum_{i=1}^N \chi_i \phi_i \pi_i - (\sum_{i=1}^N \chi_i \pi_i)(\sum_{j=1}^N \phi_j \pi_j)$ under the conditions $\bm{\pi}^\top\bm{\chi} = 0$ and $\bm{\pi}^\top\bm{\phi} = 0$.
Furthermore, the terms $\innerprod{\bm{\phi}}{-L_\mathrm{s}\bm{\phi}}_{\bm{\pi}}$ and $\innerprod{\bm{\psi}}{-L_\mathrm{s}\bm{\psi}}_{\bm{\pi}}$ coincide with the diffusivities $D_\mathrm{st}(\bm{\phi})$ and $D_\mathrm{st}(\bm{\psi})$ of the respective observables.
Here, the diffusivity of an observable is defined as one-half of the initial growth rate of the variance of its displacement:
\begin{align}
    D_\mathrm{st}(\bm{\phi}) \coloneqq \lim_{\Delta t\to 0}\frac{\mathrm{Var}(\phi_{i(\Delta t)} - \phi_{i(0)})}{2\Delta t}.
\end{align}
See Appendix~\ref{app:matrix_representation} for the derivation.
Substituting these relations into Eq.~\eqref{eq:variational_formula}, we obtain
\begin{align}
    \tau_\mathrm{st}(\bm{\chi}) = 
    \sup_{\bm{\phi}\in{H}\setminus\{\bm{0}\}}
    \inf_{\bm{\psi}\in{H}\setminus\{\bm{0}\}}
    \left\{
    \frac{\displaystyle \frac{\mathrm{Cov}_\mathrm{st}(\bm{\chi}, \bm{\phi})^2}{\mathrm{Var}_\mathrm{st}(\bm{\chi})}}
    {\displaystyle D_\mathrm{st}(\bm{\phi}) 
    + 
    \frac{\innerprod{\bm{\psi}}{L_\mathrm{a}\bm{\phi}}^2_{\bm{\pi}}}{D_\mathrm{st}(\bm{\psi})}
    }
    \right\}.
\label{variatoinalformulavar}
\end{align}

Let us briefly examine the case where the system has an equilibrium distribution.
In this case, since $L_\mathrm{a} = O$ holds, the variational formula reduces to the following form:
\begin{align}
    \tau_\mathrm{eq}(\bm{\chi}) =
    \sup_{\bm{\phi}\in{H}\setminus\{\bm{0}\}}
    \left\{
    \frac{\mathrm{Cov}_\mathrm{eq}(\bm{\chi}, \bm{\phi})^2}{\mathrm{Var}_\mathrm{eq}(\bm{\chi})D_\mathrm{eq}(\bm{\phi})}
    \right\}.
\end{align}
Here, we replaced the subscript ``$\mathrm{st}$'' with ``$\mathrm{eq}$'' to emphasize that the steady-state distribution is an equilibrium distribution.
Then, naively choosing $\bm{\phi} = \bm{\chi}$ yields $\tau_\mathrm{eq}(\bm{\chi}) \geq {\mathrm{Var}_\mathrm{eq}(\bm{\chi})}/{D_\mathrm{eq}(\bm{\chi})}$, which provides a universal lower bound for the correlation time.

\subsection{Connection to eigenvalues}
\label{subsec:connection_eigenvalues}
In this section, we discuss the relation between the intrinsic correlation time, which is the longest timescale of self-averaging, and the eigenvalues of the rate matrix and related matrices. 
Here, the intrinsic correlation time is defined as $\tau^\mathrm{int}_\mathrm{st} \coloneqq \sup_{\bm{\chi}\in{H}\setminus\{\bm{0}\}}\tau_\mathrm{st}(\bm{\chi})$. Similarly, for equilibrium systems, we define $\tau^\mathrm{int}_\mathrm{eq} \coloneqq \sup_{\bm{\chi}\in{H}\setminus\{\bm{0}\}}\tau_\mathrm{eq}(\bm{\chi})$.

Let us evaluate an upper bound on the intrinsic correlation time.
Taking the supremum of both sides of Eq.~\eqref{eq:variational_formula} over $\bm{\chi}\in{H}\setminus\{\bm{0}\}$ gives
\begin{align}
    \tau^\mathrm{int}_\mathrm{st} = 
    \sup_{\bm{\phi}\in{H}\setminus\{\bm{0}\}}
    \inf_{\bm{\psi}\in{H}\setminus\{\bm{0}\}}
    \left\{
    \frac{\norm{\bm{\phi}}^2_{\bm{\pi}}}
    {
    \innerprod{\bm{\phi}}{-L_\mathrm{s}\bm{\phi}}_{\bm{\pi}}
    + 
    \frac{\innerprod{\bm{\psi}}{L_\mathrm{a}\bm{\phi}}^2_{\bm{\pi}}}{\innerprod{\bm{\psi}}{-L_\mathrm{s}\bm{\psi}}_{\bm{\pi}}}
    }
    \right\}.
\end{align}
To obtain this expression, we applied the Cauchy--Schwarz inequality to the numerator on the right-hand side of the variational formula, yielding $\innerprod{\bm{\chi}}{\bm{\phi}}^2_{\bm{\pi}}/\norm{\bm{\chi}}^2_{\bm{\pi}} \leq \norm{\bm{\phi}}^2_{\bm{\pi}}$, where equality is achieved by $\bm{\chi} \propto \bm{\phi}$.
Since $\innerprod{\bm{\psi}}{-L_\mathrm{s}\bm{\psi}}_{\bm{\pi}} \geq 0$ for any $\bm{\psi}\in\mathbb{R}^N$, the second term in the denominator is non-negative.
Thus, we obtain an upper bound on the intrinsic correlation time as
\begin{align}
    \tau^\mathrm{int}_\mathrm{st} 
    \leq
    \sup_{\bm{\phi}\in{H}\setminus\{\bm{0}\}}
    \left\{
    \frac{\norm{\bm{\phi}}^2_{\bm{\pi}}}
    {\innerprod{\bm{\phi}}{-L_\mathrm{s}\bm{\phi}}_{\bm{\pi}}}
    \right\} = \sup_{\bm{\phi}\in{H}\setminus\{\bm{0}\}}
    \left\{
    \frac{\mathrm{Var}_\mathrm{st}(\bm{\phi})}
    {D_\mathrm{st}(\bm{\phi})}
    \right\}. \label{eq:rayleigh_quotient} 
\end{align}

The intrinsic correlation time can be bounded by the spectral gap of the self-adjoint matrix $L_\mathrm{s}$.
Let $(\lambda^{(\mathrm{s})}_1,\ldots, \lambda^{(\mathrm{s})}_N)$ be the eigenvalues of $L_\mathrm{s}$ and arrange them in descending order as $0 = \lambda^{(\mathrm{s})}_1 > \lambda^{(\mathrm{s})}_2 \geq \cdots \geq \lambda^{(\mathrm{s})}_N$~\footnote{The inequality $0 > \lambda^{(\mathrm{s})}_2$ is guaranteed by the uniqueness of the steady-state distribution, because $L_\mathrm{s}$ is negative semi-definite and $\innerprod{\bm{x}}{-L_\mathrm{s}\bm{x}}_{\bm{\pi}} = 0$ if and only if $\bm{x} \propto (1, \ldots, 1)^\top$.}.
Evaluating the right-hand side of Eq.~\eqref{eq:rayleigh_quotient}, which corresponds to the supremum of the reciprocal of the Rayleigh quotient for $-L_\mathrm{s}$, we obtain:
\begin{align}
    \tau^\mathrm{int}_\mathrm{st} 
    \leq -\frac{1}{\lambda^{(\mathrm{s})}_2}. \label{eq:spectral_gap} 
\end{align}
If $L = L_\mathrm{s}$, as is the case under detailed balance, then $(\lambda^{(\mathrm{s})}_1,\ldots, \lambda^{(\mathrm{s})}_N)$ equals $(\lambda_1, \ldots, \lambda_N)$, which consistently recovers Eq.~\eqref{eq:slowest_correlation}.

While Eq.~\eqref{eq:spectral_gap} provides an upper bound for the intrinsic correlation time, we can also derive a lower bound. 
Specifically, $\tau^\mathrm{int}_\mathrm{st}$ is lower bounded by the maximum real part of the non-zero eigenvalues of $-L^+$ (the reciprocal of the nonzero eigenvalue of $-L$):
\begin{align}
    \max_{i\in\{2, \ldots, N\}}\mathrm{Re}\left(- \frac{1}{\lambda_i}\right) \leq \tau^\mathrm{int}_\mathrm{st}. \label{eq:lower_bound} 
\end{align}
Note that Eq.~\eqref{eq:lower_bound} is not derived from the variational formula in Eq.~\eqref{eq:variational_formula}; rather, it follows directly from the matrix representation of the correlation time [Eq.~\eqref{eq:matrix_representation}].
The derivation is provided in Appendix~\ref{app:proof_lower}.

Equality holds in Eq.~\eqref{eq:lower_bound} if the matrix $L$ is normal.
Here, $L$ is said to be normal if it satisfies $L L^* = L^* L$.
Furthermore, when $L$ is normal, the eigenvalues of $L_\mathrm{s}$ satisfy $\lambda^{(\mathrm{s})}_i = \mathrm{Re}(\lambda_i)$ for all $i \in \{1, \ldots, N\}$.
Combining these facts with Eqs.~\eqref{eq:spectral_gap} and~\eqref{eq:lower_bound} yields
\begin{align}
    \tau^\mathrm{int}_\mathrm{st} 
    = \max_{i\in\{2, \ldots, N\}}\mathrm{Re}\left(-\frac{1}{\lambda_i}\right) \leq -\frac{1}{\mathrm{Re}(\lambda_2)},
    \label{eq:eigenvalue_normal}
\end{align}
where the eigenvalues are ordered as $0 = \mathrm{Re}(\lambda_1) \geq \mathrm{Re}(\lambda_2) \geq \cdots \geq \mathrm{Re}(\lambda_N)$.
We provide a detailed discussion in Appendix~\ref{app:eigenvalue_normal}.
For example, if the system is in equilibrium (i.e., when detailed balance holds, $L = L^*$), $L$ is normal by definition.
The converse is not generally true; the normality of $L$ does not necessarily imply $L = L^*$.

\subsection{Acceleration of self-averaging processes}
\label{subsec:acceleration_self}

In this section, we discuss the acceleration of self-averaging based on the variational formula.
The variational formula implies that, starting from any equilibrium system, breaking detailed balance never increases and may decrease correlation times.

To clarify this notion, let us consider a rate matrix $R$ and a reference rate matrix $R^\mathrm{eq}:= [R+\Pi(\bm{\pi} )R^{\top} \Pi(\bm{\pi})^{-1}]/2$ with an equilibrium distribution $\bm{\pi}$.
The matrices $R$ and $R^\mathrm{eq}$ satisfy the following two conditions: 
(a) the matrices $R$ and $R^\mathrm{eq}$ share the same steady-state distribution $\bm{\pi}$; and 
(b) the self-adjoint component of $L = R^\top$, given by $L_\mathrm{s} \coloneqq (L + L^*)/2$, coincides with $L^\mathrm{eq} \coloneqq (R^\mathrm{eq})^\top$.
Note that the condition $L_\mathrm{s} = L^\mathrm{eq}$ is equivalent to the preservation of the diffusivity of every observable.
Let $\tau_\mathrm{st}(\bm{\chi})$ and $\tau_\mathrm{eq}(\bm{\chi})$ be the correlation times corresponding to $R$ and $R^\mathrm{eq}$, respectively.
For any $R$ that satisfies the conditions (a) and (b) and any nonconstant observable $\bm{\chi}\in\mathbb{R}^N$, these correlation times satisfy the following inequality:
\begin{align}
    \tau_\mathrm{st}(\bm{\chi}) \leq \tau_\mathrm{eq}(\bm{\chi}). \label{eq:acceleration_self} 
\end{align}
In this scheme, although the timescale of diffusion in the system remains unchanged, breaking detailed balance can accelerate self-averaging.
We note that an inequality equivalent to Eq.~\eqref{eq:acceleration_self} is presented in Ref.~\cite{huang2023variational} for general Markov processes, and a corresponding inequality is introduced in Ref.~\cite{rey2015irreversible} for overdamped Langevin systems, in the context of reducing the asymptotic variance.

Equation~\eqref{eq:acceleration_self} can be derived as follows.
For any $\bm{\phi}, \bm{\psi}\in{H}\setminus\{\bm{0}\}$, the following inequality holds, since the second term in the denominator on the left-hand side is non-negative:
\begin{align}
    \frac{\frac{\innerprod{\bm{\chi}}{\bm{\phi}}^2_{\bm{\pi}}}{\norm{\bm{\chi}}^2_{\bm{\pi}}}}
    {\innerprod{\bm{\phi}}{-L_\mathrm{s}\bm{\phi}}_{\bm{\pi}}
    + 
    \frac{\innerprod{\bm{\psi}}{L_\mathrm{a}\bm{\phi}}^2_{\bm{\pi}}}{\innerprod{\bm{\psi}}{-L_\mathrm{s}\bm{\psi}}_{\bm{\pi}}}
    }
    \leq 
    \frac{\frac{\innerprod{\bm{\chi}}{\bm{\phi}}^2_{\bm{\pi}}}{\norm{\bm{\chi}}^2_{\bm{\pi}}}}{\innerprod{\bm{\phi}}{-L_\mathrm{s}\bm{\phi}}_{\bm{\pi}}}.
\end{align}
This inequality is preserved upon taking the infimum over $\bm{\psi}$ of the left-hand side and the supremum over $\bm{\phi}$ of both sides. 
This operation yields $\tau_\mathrm{st}(\bm{\chi})$ on the left-hand side and $\tau_\mathrm{eq}(\bm{\chi})$ on the right-hand side because $L_s= L^{\rm eq}$.
Later in this paper, we analytically demonstrate this acceleration using a unicyclic four-state model.

\subsubsection{Normal backward Kolmogorov matrix}
\label{subsubsec:normal_backward}
If the matrix $L$ is normal, there is a clear relationship between the acceleration of self-averaging and the eigenvalues of the rate matrix.
Let us recall the reference rate matrix $R^\mathrm{eq}$ and its transpose $L^\mathrm{eq}$.
Suppose that $L$ satisfies conditions (a) and (b), and is additionally normal (i.e., $LL^* = L^*L$).
The normality of $L$ implies that its self-adjoint component $L_\mathrm{s}$ and skew-adjoint component $L_\mathrm{a}$ commute.
Consequently,  $L_\mathrm{s} (=L^\mathrm{eq})$ and $L_\mathrm{a}$ can be simultaneously diagonalized.

Let $(\lambda^\mathrm{eq}_1,\ldots,\lambda^\mathrm{eq}_N)$
be the eigenvalues of $R^\mathrm{eq}$, ordered such that
$0=\lambda^\mathrm{eq}_1 >
\lambda^\mathrm{eq}_2 \geq \cdots \geq
\lambda^\mathrm{eq}_N$.
Since $L$ is normal, the eigenvalues of $R$ (and $L$)
can be written as
$(\lambda^\mathrm{eq}_1+\mathrm{i}\omega_1,\ldots,
\lambda^\mathrm{eq}_N+\mathrm{i}\omega_N)$
with $\omega_i\in\mathbb{R}$.
This is because $L_\mathrm{s}(=L^\mathrm{eq})$ and $L_\mathrm{a}$ share the identical eigenvectors $\bm{v}_i$ such that $L_\mathrm{s}\bm{v}_i = \lambda^\mathrm{eq}_i\bm{v}_i$ and $L_\mathrm{a}\bm{v}_i = \mathrm{i}\omega_i\bm{v}_i$.
Here, the eigenvalues of $L_\mathrm{s}$ are real because $L_\mathrm{s}$ is self-adjoint, whereas those of $L_\mathrm{a}$ are purely imaginary because $L_\mathrm{a}$ is skew-adjoint.
Furthermore, the normality of $L$ ensures that the left eigenvectors $\bm{u}_i$ can be chosen to satisfy $\bm{u}_i = \Pi(\bm{\pi})\bm{v}_i$~\footnote{This can be shown as follows. By the spectral theorem for normal operators with respect to $\innerprod{\cdot}{\cdot}_{\bm{\pi}}$, the right eigenvectors form an orthonormal basis satisfying $\bm{v}_i^\dag \Pi(\bm{\pi})\bm{v}_j = \delta_{ij}$. 
This yields the spectral decomposition $L = \sum_j \lambda_j \bm{v}_j \bm{v}_j^\dag \Pi(\bm{\pi})$. 
Multiplying this decomposition from the left by $(\Pi(\bm{\pi})\bm{v}_i)^\dag = \bm{v}_i^\dag \Pi(\bm{\pi})$, we obtain $(\Pi(\bm{\pi})\bm{v}_i)^\dag L = \lambda_i (\Pi(\bm{\pi})\bm{v}_i)^\dag$, which allows us to set the left eigenvectors as $\bm{u}_i^\dag = (\Pi(\bm{\pi})\bm{v}_i)^\dag$, or equivalently, $\bm{u}_i = \Pi(\bm{\pi})\bm{v}_i$.}.

In this scenario, Eq.~\eqref{eq:acceleration_self} can be rewritten with explicit dependence on the eigenvalues: 
\begin{align}
    \tau_\mathrm{st}(\bm{\chi}) &=\mathrm{Re}(\tau_\mathrm{st}(\bm{\chi}))\notag\\
    &= \mathrm{Re}\left(\frac{1}{\norm{\bm{\chi}}^2_{\bm{\pi}}}  \sum_{i=2}^N \frac{-1}{\lambda^\mathrm{eq}_i + \mathrm{i}\omega_i} |\bm{u}_i^\dag \bm{\chi}|^2 \right)\notag\\
    &= \frac{1}{\norm{\bm{\chi}}^2_{\bm{\pi}}}\sum^N_{i = 2}\frac{-\lambda^\mathrm{eq}_i}{(\lambda^\mathrm{eq}_i)^2 + \omega^2_i}|\bm{u}^\dag_i\bm{\chi}|^2\notag\\
    &\leq \frac{1}{\norm{\bm{\chi}}^2_{\bm{\pi}}}\sum^N_{i = 2}\left(-\frac{1}{\lambda^\mathrm{eq}_i} \right)|\bm{u}^\dag_i\bm{\chi}|^2 \notag\\
    &= \tau_\mathrm{eq}(\bm{\chi}), \label{eq:correlation_normal} 
\end{align}
where the second equality follows by expanding Eq.~\eqref{eq:matrix_representation} in $L^+ = \sum_{i=2}^N 1/(\lambda_i^{\rm eq} + \mathrm{i}\omega_i) \bm{v}_i \bm{u}_i^{\dagger}$ with $\Pi(\bm{\pi})\bm{v}_i = \bm{u}_i$, and the last equality follows from Eq.~\eqref{eq:correlation_equilibrium}.
For each mode with non-zero $\omega_i$, oscillations reduce its contribution to the correlation time while leaving its exponential decay rate unchanged.

\subsection{Thermodynamic bounds on correlation times}
\label{subsec:thermodynamic_bounds}
In this section, we discuss thermodynamic aspects of correlation times.

Let us begin by introducing the concept of the entropy production rate (EPR), which is a representative measure of thermodynamic irreversibility of the system.
We assume the weak reversibility of transitions and the local detailed balance condition: 
(i) $R^{(\nu)}_{ij} > 0 \implies R^{(\nu)}_{ji} > 0$ for all $i, j$, and $\nu$; 
(ii) $R^{(\nu)}_{ji}/R^{(\nu)}_{ij} = \exp(s^{(\nu)}_{ji})$ for $i, j$ such that $R^{(\nu)}_{ij} > 0$ ($R^{(\nu)}_{ji} > 0$), where $s^{(\nu)}_{ji}$ is the entropy change in the bath $\nu$ due to the transition from the $i$-th state to the $j$-th state, with the
Boltzmann constant set to unity.
In this setup, the EPR in the steady-state is defined as
\begin{align}
    \dot{\Sigma}_\mathrm{st} \coloneqq \frac{1}{2}\sum_{i,j:i \neq j}\sum_{\nu}(R^{(\nu)}_{ji}\pi_i - R^{(\nu)}_{ij}\pi_j)s^{(\nu)}_{ji}.
\end{align}
Here, the summation is taken over $\nu$ and $(i, j) \in \{1, \ldots, N\}^2$ with $i \neq j$ for which $R^{(\nu)}_{ji} > 0$ ($R^{(\nu)}_{ij} > 0$).
Note that the EPR is non-negative, and it is zero if and only if the system satisfies the detailed balance condition.

\subsubsection{Thermodynamic bounds regarding acceleration of self-averaging}
\label{subsubsec:thermodynamic_bounds}
The EPR imposes a fundamental limit on the acceleration of self-averaging.
Recall the rate matrices $R$ and $R^\mathrm{eq}$ with their corresponding correlation times $\tau_\mathrm{st}(\bm{\chi})$ and $\tau_\mathrm{eq}(\bm{\chi})$.
Equation~\eqref{eq:acceleration_self} implies that breaking detailed
balance can only reduce or leave unchanged the correlation time of
any observable.
Our main result establishes a thermodynamic upper bound on this
reduction:
\begin{align}
    \tau_\mathrm{eq}(\bm{\chi}) - \tau_\mathrm{st}(\bm{\chi})
    \leq
    \frac{\kappa_\mathrm{eq}(\tau^\mathrm{int}_\mathrm{eq})^2}{4}
    \tau_\mathrm{st}(\bm{\chi})\dot{\Sigma}_\mathrm{st},
    \label{eq:speed_limit}
\end{align}
where the coefficient $\kappa_\mathrm{eq}$ is the mixing rate of the reference
equilibrium system~\cite{kolchinsky2024thermodynamic}, defined as
\begin{align}
    \kappa_\mathrm{eq}
    \coloneqq
    \max_{i, j: i\neq j}
    \frac{R^\mathrm{eq}_{ji}\pi_i+R^\mathrm{eq}_{ij}\pi_j}
    {2\pi_i\pi_j}.
    \label{eq:mixing_rate}
\end{align}
Here, $R^\mathrm{eq}_{ij}$ denotes the $(i,j)$ element of
$R^\mathrm{eq}$.
Physically, $\kappa_\mathrm{eq}$ characterizes the maximum rate at which probability can flow between different regions of state space~\cite{kolchinsky2024thermodynamic}.

Inequality~\eqref{eq:speed_limit} implies a trade-off between
the acceleration of self-averaging and the EPR.
Any strict reduction in the correlation time
requires positive EPR, where the left-hand side quantifies the reduction in the correlation
time relative to the reference equilibrium system.
We highlight that the upper bound takes a separable form: it is given by the product of a kinetic coefficient and a thermodynamic cost.
The kinetic coefficient, $\kappa_\mathrm{eq}(\tau^\mathrm{int}_\mathrm{eq})^2/4$, has the dimension of time and is determined solely by the reference rate matrix $R^\mathrm{eq}$. Therefore, this coefficient is common to all observables and all systems with the same reference rate matrix $R^\mathrm{eq}$.
The thermodynamic cost, $\tau_\mathrm{st}(\bm{\chi})\dot{\Sigma}_\mathrm{st}$, is the entropy production over the correlation time of $\bm{\chi}$.

Let us briefly outline the derivation of Eq.~\eqref{eq:speed_limit}.
We define a function $F(\bm{\phi}, \bm{\psi})$ for $\bm{\phi}\in {H}\setminus\{\bm{0}\}$ and $\bm{\psi} \in {H}\setminus\{\bm{0}\}$ as 
$F(\bm{\phi}, \bm{\psi}) \coloneqq {\innerprod{\bm{\psi}}{L_\mathrm{a}\bm{\phi}}^2_{\bm{\pi}}}/{\innerprod{\bm{\psi}}{-L_\mathrm{s}\bm{\psi}}_{\bm{\pi}}} \geq 0$, 
which corresponds to the second term in the denominator of the variational formula [Eq.~\eqref{eq:variational_formula}].
Note that $F(\bm{\phi}, \bm{\psi})$ is invariant under sign inversion of $\bm{\phi}$ and $\bm{\psi}$.
Applying the variational formula yields 
\begin{align}
    \frac{1}{\tau_\mathrm{st}(\bm{\chi})} 
    - \frac{1}{\tau_\mathrm{eq}(\bm{\chi})} 
    \leq 
    \frac{1}{\norm{\bm{\chi}}^2_{\bm{\pi}}\tau_\mathrm{eq}(\bm{\chi})^2}\sup_{\bm{\psi}\in{H}\setminus\{\bm{0}\}} F(L^+_\mathrm{s}\bm{\chi}, \bm{\psi}).\label{eq:bound_incremental} 
\end{align}
This upper bound can be connected to the EPR via the inequality
\begin{align}
    \sup_{\bm{\psi}\in{H}\setminus\{\bm{0}\}}
    F(\bm{\phi}, \bm{\psi}) \leq \frac{1}{4}\kappa_\mathrm{eq}(\tau^\mathrm{int}_\mathrm{eq})^2\innerprod{\bm{\phi}}{-L_\mathrm{s}\bm{\phi}}_{\bm{\pi}} \dot{\Sigma}_\mathrm{st}. \label{eq:bound_F} 
\end{align}
Equality holds for all $\bm{\phi}\in {H}\setminus\{\bm{0}\}$ if and only if the system is in equilibrium, in which case both sides vanish.
Then, taking $\bm{\phi} = L^+_\mathrm{s}\bm{\chi}$ leads to $\innerprod{\bm{\phi}}{-L_\mathrm{s}\bm{\phi}}_{\bm{\pi}} = \innerprod{L^+_\mathrm{s}\bm{\chi}}{-L_\mathrm{s}(L^+_\mathrm{s}\bm{\chi})}_{\bm{\pi}} = \innerprod{\bm{\chi}}{-L^+_\mathrm{s}\bm{\chi}}_{\bm{\pi}} = \norm{\bm{\chi}}^2_{\bm{\pi}}\tau_\mathrm{eq}(\bm{\chi})$, since $L_\mathrm{s} = L^\mathrm{eq}$.
Therefore, substituting Eq.~\eqref{eq:bound_F} with $\bm{\phi} = L^+_\mathrm{s}\bm{\chi}$ into Eq.~\eqref{eq:bound_incremental} and multiplying both sides by $\tau_\mathrm{eq}(\bm{\chi})\tau_\mathrm{st}(\bm{\chi})$ yields the desired bound [Eq.~\eqref{eq:speed_limit}].
We provide the proofs of Eqs.~\eqref{eq:bound_incremental} and~\eqref{eq:bound_F} in Appendices~\ref{app:proof_bound} and~\ref{app:proof_bound_F}, respectively.

While Eq.~\eqref{eq:speed_limit} bounds the acceleration of
self-averaging for each observable, we can also quantify
the acceleration of the slowest self-averaging process
in the system.
In this spirit, we derive an observable-independent bound regarding the intrinsic correlation times:
\begin{align}
    \tau^\mathrm{int}_\mathrm{eq}
    -\tau^\mathrm{int}_\mathrm{st}
    \leq
    \frac{\kappa_\mathrm{eq}(\tau^\mathrm{int}_\mathrm{eq})^2}{4}
    \tau^\mathrm{int}_\mathrm{st}\dot{\Sigma}_\mathrm{st}.
    \label{eq:bound_bottleneck}
\end{align}
This inequality establishes a trade-off between the reduction
in the intrinsic correlation time and the entropy production over the intrinsic correlation time of the nonequilibrium system ($\tau^\mathrm{int}_\mathrm{st}\dot{\Sigma}_\mathrm{st}$).

Equation~\eqref{eq:bound_bottleneck} can be derived as follows.
Let us choose an observable $\bm{\chi}^\star$ such that $\tau_\mathrm{eq}(\bm{\chi}^\star) = \tau^\mathrm{int}_\mathrm{eq}$.
Then, we have $\tau^\mathrm{int}_\mathrm{st} \geq \tau_\mathrm{st}(\bm{\chi}^\star)$ by the definition of $\tau^\mathrm{int}_\mathrm{st}$, and thus we obtain $\tau_\mathrm{eq} (\bm{\chi}^\star)- \tau_\mathrm{st}(\bm{\chi}^\star) \geq \tau^\mathrm{int}_\mathrm{eq} - \tau^\mathrm{int}_\mathrm{st}$.
Substituting these relations into Eq.~\eqref{eq:speed_limit} and noting that $\tau_\mathrm{st}(\bm{\chi}^\star)\dot{\Sigma}_\mathrm{st} \leq \tau^\mathrm{int}_\mathrm{st}\dot{\Sigma}_\mathrm{st}$ yields Eq.~\eqref{eq:bound_bottleneck}.

\subsubsection{Lower bound on correlation times}
\label{subsubsec:lower_bounds}

We introduce a universal lower bound on correlation times, which parallels the seminal result on overdamped Langevin systems~\cite{dechant2023thermodynamic}.

To this end, we employ a graph-theoretic description of Markov jump processes~\cite{schnakenberg1976network,yoshimura2023housekeeping}.
First, we identify each state $i\in\{1, \ldots, N\} \eqqcolon \mathcal{N}$ as a node.
Then, for each bath $\nu$, we associate a directed edge $e \coloneqq (\nu, i\to j)$ for every feasible transition from the $i$-th state to the $j$-th state, where feasibility means $R^{(\nu)}_{ji} > 0$.
The set of all such directed edges is defined as $\mathcal{E}^\mathrm{all} \coloneqq \{e = (\nu, i\to j) \mid R^{(\nu)}_{ji} > 0\}$.
Due to weak reversibility, for any directed edge $e = (\nu, i\to j) \in \mathcal{E}^\mathrm{all}$, its reversed edge $-e \coloneqq (\nu, j\to i)$ also belongs to $\mathcal{E}^\mathrm{all}$.
To avoid redundancy, we choose one edge from each reverse pair $(e, -e)$ to form a subset $\mathcal{E} \subset \mathcal{E}^\mathrm{all}$.
The resulting loopless directed graph $\mathcal{G} \coloneqq (\mathcal{N}, \mathcal{E})$, which may be a multigraph depending on the number of baths, characterizes the topology regarding the feasible transitions in the Markov jump process.
For notational convenience, we write the associated bath, source node, and target node of an edge $e = (\nu, i\to j)$ as $\nu(e) = \nu$, $\mathrm{s}(e) = i$, and $\mathrm{t}(e) = j$.

The graph-theoretic description simplifies the expression for the EPR. 
For each edge $e = (\nu, i\to j)\in\mathcal{E}$, let $j_e(\bm{\pi}) \coloneqq R^{(\nu)}_{ji}\pi_i - R^{(\nu)}_{ij}\pi_j$ and $f_e(\bm{\pi}) \coloneqq \ln (R^{(\nu)}_{ji}\pi_i) - \ln(R^{(\nu)}_{ij}\pi_j)$ denote the probability current and thermodynamic force, respectively.
Then, the EPR is compactly expressed as
\begin{align}
    \dot{\Sigma}_\mathrm{st} = \sum_{e\in\mathcal{E}}j_e(\bm{\pi})f_e(\bm{\pi}). \label{eq:epr_current}
\end{align}
Because $j_e(\bm{\pi})$ and $f_e(\bm{\pi})$ always share the same sign, the EPR is non-negative and vanishes if and only if $j_e(\bm{\pi}) = 0$ for all $e\in\mathcal{E}$ (i.e., when detailed balance holds).

Now we can introduce the lower bound on the correlation time, which is given in the following inequality:
\begin{align}
    \tau_\mathrm{st}(\bm{\chi}) 
    \geq
    \sup_{\bm{\phi}\in{H}\setminus\{\bm{0}\}}
    \left\{
    \frac{\displaystyle\frac{\mathrm{Cov}_\mathrm{st}(\bm{\chi}, \bm{\phi})^2}{\mathrm{Var}_\mathrm{st}(\bm{\chi})}}
    {D_\mathrm{st}(\bm{\phi}) 
    + 
    \dot{\Sigma}_\mathrm{st}\mathrm{Var}_\mathrm{EPR}\left(\mathsf{B}^\top_+(\bm{\phi}/2)\right)
    }
    \right\}.
    \label{eq:thermodynamic_lower} 
\end{align}
Let us introduce the definitions of the symbols $\mathrm{Var}_\mathrm{EPR}$ and $\mathsf{B}^\top_+\bm{\phi}$.
For $\dot{\Sigma}_\mathrm{st}>0$, the quantity $\mathrm{Var}_\mathrm{EPR}(\bm{x})$ denotes the variance of an edge-valued vector $\bm{x}\in\mathbb{R}^{|\mathcal{E}|}$ with respect to the weights $q_e \coloneqq j_e(\bm{\pi})f_e(\bm{\pi})/\dot{\Sigma}_\mathrm{st}$ for $e\in\mathcal{E}$.
If the EPR is zero, $\mathrm{Var}_\mathrm{EPR}(\bm{x})$ does not contribute to Eq.~\eqref{eq:thermodynamic_lower} because $\lim_{\dot{\Sigma}_\mathrm{st}\to +0}\dot{\Sigma}_\mathrm{st}\mathrm{Var}_\mathrm{EPR}(\bm{x})=0$, although the limit $\lim_{\dot{\Sigma}_\mathrm{st} \to +0}\mathrm{Var}_\mathrm{EPR}(\bm{x})$ may not be unique. We formally let $\mathrm{Var}_\mathrm{EPR}(\bm{x}) = 0$ if the EPR is zero.
Note that $q_e \geq 0$ and $\sum_{e\in\mathcal{E}}q_e = 1$ hold, so $(q_e)_{e\in\mathcal{E}}$ is a probability distribution over $\mathcal{E}$.
Consequently, the EPR-weighted variance is defined as $\mathrm{Var}_{\mathrm{EPR}}(\bm{x}) \coloneqq \sum_{e\in\mathcal{E}}x^2_eq_e - (\sum_{e\in\mathcal{E}}x_eq_e)^2$ with $[\bm{x}]_e = x_e$.
On the other hand, $\mathsf{B}_+\in\mathbb{R}^{N\times|\mathcal{E}|}$ is the unoriented incidence matrix of the graph $\mathcal{G}$, defined as $[\mathsf{B}_+]_{i, e} \coloneqq \delta_{\mathrm{s}(e)i} + \delta_{\mathrm{t}(e)i}$.
Thus, $[\mathsf{B}^\top_+(\bm{\phi}/2)]_{e} = (\phi_{\mathrm{s}(e)} + \phi_{\mathrm{t}(e)})/2$ gives the ``average'' of the observable across an edge $e$.

Equation~\eqref{eq:thermodynamic_lower} follows directly by applying the following bound on $F(\bm{\phi}, \bm{\psi})=\innerprod{\bm{\psi}}{L_\mathrm{a}\bm{\phi}}^2_{\bm{\pi}}/{D_\mathrm{st}(\bm{\psi})}$ to the variational formula [Eq.~\eqref{variatoinalformulavar}]:
\begin{align}
    \sup_{\bm{\psi}\in{H}\setminus\{\bm{0}\}}
    F(\bm{\phi}, \bm{\psi}) \leq 
    \dot{\Sigma}_\mathrm{st}\mathrm{Var}_\mathrm{EPR}\left(\frac{1}{2}\mathsf{B}^\top_+\bm{\phi}\right).\label{eq:bound_F2}
\end{align}
Although this inequality gives an upper bound on $\sup_{\bm{\psi}\in{H}\setminus\{\bm{0}\}}F(\bm{\phi}, \bm{\psi})$ analogous to Eq.~\eqref{eq:bound_F}, it is derived via a distinct approach.
We provide the proof of Eq.~\eqref{eq:bound_F2} in Appendix~\ref{app:proof_bound_F2}.

Based on Eq.~\eqref{eq:thermodynamic_lower}, we can derive an asymptotic lower bound on the EPR. 
First, Popoviciu's inequality on variances gives $\mathrm{Var}_\mathrm{EPR}(\bm{x}) \leq (\max_{e}x_e - \min_{e}x_e)^2/4$. 
Substituting $\bm{x} = \mathsf{B}^\top_+\bm{\phi}/2$ and noting that $\min_i\phi_i \leq \min_e(\phi_{\mathrm{s}(e)} + \phi_{\mathrm{t}(e)})/2$ and $\max_e(\phi_{\mathrm{s}(e)} + \phi_{\mathrm{t}(e)})/2 \leq \max_i\phi_i$ hold, we obtain $\mathrm{Var}_\mathrm{EPR}(\mathsf{B}^\top_+\bm{\phi}/2) \leq (\Delta[\bm{\phi}])^2/4$, where $\Delta[\bm{\phi}] \coloneqq \max_i\phi_i - \min_i\phi_i$ is the range of the observable. Dropping the supremum in Eq.~\eqref{eq:thermodynamic_lower} and applying this inequality gives the weaker bound 
\begin{align}
\tau_\mathrm{st}(\bm{\chi}) 
    \geq
    \frac{4\mathrm{Cov}_\mathrm{st}(\bm{\chi}, \bm{\phi})^2}{\mathrm{Var}_\mathrm{st}(\bm{\chi}) (4D_\mathrm{st}(\bm{\phi}) 
    + 
    \dot{\Sigma}_\mathrm{st}(\Delta[\bm{\phi}])^2) },
\end{align}
valid for any $\bm{\phi}\in{H}\setminus\{\bm{0}\}$. Rearranging this bound for the EPR yields
\begin{align}
    \dot{\Sigma}_\mathrm{st} \geq \frac{4}{(\Delta[\bm{\phi}])^2}\left(\frac{\mathrm{Cov}_\mathrm{st}(\bm{\chi}, \bm{\phi})^2}{\tau_\mathrm{st}(\bm{\chi})\mathrm{Var}_\mathrm{st}(\bm{\chi})} - D_\mathrm{st}(\bm{\phi})\right), \label{eq:lower_bound_EPR}
\end{align}
for any vectors $\bm{\phi}\in{H}\setminus\{\bm{0}\}$ and $ \bm{\chi}\in{H}\setminus\{\bm{0}\}$.
Furthermore, invoking the asymptotic relation in Eq.~\eqref{eq:asymptotic_behavior} for a sufficiently large observation time $\tau$, we arrive at an approximate lower bound:
\begin{align}
    \dot{\Sigma}_\mathrm{st} 
    \gtrapprox 
    \frac{4}{(\Delta[\bm{\phi}])^2}
    \left(\frac{2\mathrm{Cov}_\mathrm{st}(\bm{\chi}, \bm{\phi})^2}{\tau\mathrm{Var}(\bar{\chi}_\tau)} - D_\mathrm{st}(\bm{\phi})\right).
    \label{eq:estimator_EPR}
\end{align}
We mention that this bound consists of experimentally accessible quantities.
Therefore, Eq.~\eqref{eq:estimator_EPR} can serve as a practical estimator, allowing us to infer the EPR from the measurable fluctuations and covariance of observables, without requiring full knowledge of the underlying microscopic transitions.
We also note that this asymptotic inequality is consistent with the previous result~\cite{stutzer2026stochastic}.

\section{Example}
\label{sec:example}
We illustrate our results analytically and numerically using a unicyclic four-state system coupled to a single heat bath (see Appendix~\ref{app:supplemental_information} for details). 

\begin{figure}
    \centering
    \includegraphics[width=\linewidth]{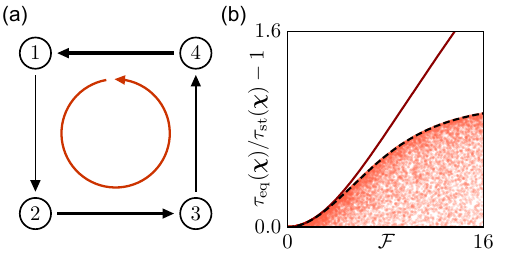}
    \caption{(a) Schematic of the model. The model consists of four states and has a cycle $1\to2\to3\to4\to1$. The transitions are classified into fast transitions (depicted by bold arrows) and slow transitions (depicted by thin arrows). (b) Validation of Eq.~\eqref{eq:speed_limit}. For illustration, we equivalently rewrite it as $\tau_\mathrm{eq}(\bm{\chi})/\tau_\mathrm{st}(\bm{\chi}) - 1 \leq \kappa_\mathrm{eq}(\tau^\mathrm{int}_\mathrm{eq})^2\dot{\Sigma}_\mathrm{st}/4$. Each orange dot represents $\tau_\mathrm{eq}(\bm{\chi})/\tau_\mathrm{st}(\bm{\chi}) - 1$ for a randomly sampled observable $\bm{\chi}$ and a randomly sampled affinity $\mathcal{F}\in[0, 16]$. The black dashed line shows the attainable supremum $\sup_{\bm{\chi}\in{H}\setminus\{\bm{0}\}}\tau_\mathrm{eq}(\bm{\chi})/\tau_\mathrm{st}(\bm{\chi}) - 1$, and the dark red curve shows the upper bound $\kappa_\mathrm{eq}(\tau^\mathrm{int}_\mathrm{eq})^2\dot{\Sigma}_\mathrm{st}/4$. While the upper bound is tight in the regime $\mathcal{F}/8 < 1$, it diverges in the limit $\mathcal{F}\to \infty$.}
    \label{fig:example}
\end{figure}

We begin by formulating the model.
Let $\mathcal{N} \coloneqq \{1, 2, 3, 4\}$ be the set of states and let $\mathcal{E} \coloneqq \{(1\to 2), (2\to 3), (3\to 4), (4\to 1)\}$ be the set of directed edges, so that the graph $\mathcal{G} = (\mathcal{N}, \mathcal{E})$ consists of the single cycle $1\to 2\to 3\to 4\to 1$.
The bath index $\nu$ is omitted for brevity.
We partition the set of directed edges into two subsets, $\mathcal{E} = \mathcal{E}_\mathrm{s} \cup \mathcal{E}_\mathrm{f}$, with $\mathcal{E}_\mathrm{s} = \{(1\to 2), (3\to 4)\}$ and $\mathcal{E}_\mathrm{f} = \{(2\to 3), (4\to 1)\}$.
Here, the subscripts ``$\mathrm{s}$'' and ``$\mathrm{f}$'' represent slow and fast transitions, respectively, which are specified by the transition rates defined below [Fig.~\ref{fig:example}(a)].

Next, we define the transition rates.
Let $\Gamma_0 > 0$ and ${r} \geq 1$ be constants, and let $\mathcal{F}_\mathrm{s} \geq 0$ and $\mathcal{F}_\mathrm{f} \geq 0$ be parameters that control the driving of the slow and fast transitions, respectively.
For each edge $e = (i \to j) \in \mathcal{E}$, the corresponding transition rates are given by
\begin{align}
    R_{ji} &= \Gamma_e e^{\mathcal{F}_\mathrm{s}/8}, \quad R_{ij} = \Gamma_e e^{-\mathcal{F}_\mathrm{s}/8} && (e \in \mathcal{E}_\mathrm{s}), \notag\\
    R_{ji} &= \Gamma_e e^{\mathcal{F}_\mathrm{f}/8}, \quad R_{ij} = \Gamma_e e^{-\mathcal{F}_\mathrm{f}/8} && (e \in \mathcal{E}_\mathrm{f}),
    \label{eq:rates_example}
\end{align}
with
\begin{align}
    \Gamma_e =
    \begin{cases}
        2\Gamma_0 / \cosh(\mathcal{F}_\mathrm{s}/8) & (e \in \mathcal{E}_\mathrm{s}),\\
        2{r}\Gamma_0 / \cosh(\mathcal{F}_\mathrm{f}/8) & (e \in \mathcal{E}_\mathrm{f}).
    \end{cases}
\end{align}
By the local detailed balance condition, the entropy change in the bath, $s_{ji} = \ln(R_{ji}/R_{ij})$, equals $\mathcal{F}_\mathrm{s}/4$ for $(i\to j)\in\mathcal{E}_\mathrm{s}$ and $\mathcal{F}_\mathrm{f}/4$ for $(i\to j)\in\mathcal{E}_\mathrm{f}$.
Summing $s_{ji}$ over all edges gives the cycle affinity $\mathcal{F} \coloneqq (\mathcal{F}_\mathrm{s} + \mathcal{F}_\mathrm{f})/2$.
We further impose the constraint
\begin{align}
    \tanh(\mathcal{F}_\mathrm{s}/8) = {r}\tanh(\mathcal{F}_\mathrm{f}/8).
    \label{eq:constraint_affinities}
\end{align}
For each $\mathcal{F}_\mathrm{s} \geq 0$, this constraint uniquely determines $\mathcal{F}_\mathrm{f}$, which satisfies $0 \leq \mathcal{F}_\mathrm{f} \leq \mathcal{F}_\mathrm{s}$.
Therefore, for fixed ${r}$, we can control the model with a single parameter, which we take to be $\mathcal{F} \geq 0$.
For ${r} = 1$, Eq.~\eqref{eq:constraint_affinities} gives $\mathcal{F}_\mathrm{s} = \mathcal{F}_\mathrm{f} = \mathcal{F}$, and all edges become equivalent; we refer to this case as the uniform system.

This model has three clear properties that are convenient for the illustration.

First, the steady-state distribution is uniform for any $\mathcal{F}$: $\bm{\pi} = (1/4, 1/4, 1/4, 1/4)^\top$.
This fact is confirmed as follows. Under the uniform distribution, the probability current on each edge is
$j_e(\bm{\pi}) = \Gamma_0 \tanh(\mathcal{F}_\mathrm{s}/8)$ for $e \in \mathcal{E}_\mathrm{s}$ and
$j_e(\bm{\pi}) = {r}\Gamma_0 \tanh(\mathcal{F}_\mathrm{f}/8)$ for $e \in \mathcal{E}_\mathrm{f}$.
By Eq.~\eqref{eq:constraint_affinities}, these currents coincide, so the inflow and outflow of probability balance at every state.
Consequently, the adjoint of any real matrix $A$ reduces to its transpose, $A^* = A^\top$.

Second, the symmetric part $L_\mathrm{s} = (L + L^\top)/2$ is independent of $\mathcal{F}$, and thus $L_\mathrm{s} = (R^\mathrm{eq})^\top$ for any $\mathcal{F} \geq 0$.
Here, $R^\mathrm{eq}$ denotes the rate matrix at $\mathcal{F}_\mathrm{s}= \mathcal{F}_\mathrm{f}= 0$, the only case in which detailed balance holds.
Thus, $R^\mathrm{eq}$ serves as the reference rate matrix satisfying conditions (a) and (b) introduced in Sec.~\ref{subsec:acceleration_self}, and we can control the degree to which detailed balance is broken by varying $\mathcal{F}$ while keeping the diffusivity of every observable unchanged.

Third, the equilibrium mixing rate and the EPR take simple analytical forms for any $\mathcal{F} \geq 0$.
Specifically, the equilibrium mixing rate is given by
\begin{align}
    \kappa_\mathrm{eq} = 8{r}\Gamma_0, \label{eq:mixing_rate_example}
\end{align}
and the EPR is given by
\begin{align}
    \dot{\Sigma}_\mathrm{st} = \Gamma_0 \mathcal{F} \tanh(\mathcal{F}_\mathrm{s}/8). \label{eq:epr_example}
\end{align}
In contrast, the eigenvalues and eigenvectors in the nonuniform case (${r} > 1$) have complicated analytical expressions, which makes them difficult to handle and interpret.
For the uniform system, however, the eigenvalues and eigenvectors also admit simple analytical expressions, as shown below.

In Secs.~\ref{subsec:uniform_system} and~\ref{subsec:inference_epr}, we set $\Gamma_0 = 1$ for illustration.

\subsection{Uniform system}
\label{subsec:uniform_system}
Let us consider the uniform unicyclic system with ${r} = 1$.
The eigenvalues of the rate matrix can be obtained analytically as $\lambda_1 = 0$, $\lambda_2 = -4\Gamma_0(1 + \mathrm{i}\tanh(\mathcal{F}/8))$, $\lambda_3 = -4\Gamma_0(1 - \mathrm{i}\tanh(\mathcal{F}/8))$, and $\lambda_4 = -8\Gamma_0$.
The corresponding eigenvectors are provided in Appendix~\ref{app:uniform_system}.
Furthermore, since $L L^\top = L^\top L$, the backward Kolmogorov matrix $L$ is normal for any $\mathcal{F}\geq 0$.
Therefore, Eq.~\eqref{eq:eigenvalue_normal} yields the analytical expression for the intrinsic correlation time:
\begin{align}
    \tau^\mathrm{int}_\mathrm{st} = \frac{1}{4\Gamma_0 (1 + \tanh^2(\mathcal{F}/8))}.
\end{align}
This intrinsic correlation time decreases monotonically with $\mathcal{F}$ and approaches its infimum $1/(8\Gamma_0)$ as $\mathcal{F}\to\infty$.
When detailed balance is satisfied ($\mathcal{F} = 0$), it attains its maximum value, $\tau^\mathrm{int}_\mathrm{eq} = 1/(4\Gamma_0)$.

Next, we demonstrate the acceleration of self-averaging.
Recall that $R^\mathrm{eq} = (L_\mathrm{s})^\top$ is the reference rate matrix for $R$, satisfying conditions (a) and (b) introduced in Sec.~\ref{subsec:acceleration_self}.
From this viewpoint, the monotonic decrease of $\tau^\mathrm{int}_\mathrm{st}$ with $\mathcal{F}$ can be interpreted as the acceleration of self-averaging of the slowest mode.
This acceleration can also be understood at the level of a specific observable.
Choosing $\bm{\chi} = (1, 0, -1, 0)^\top$ and substituting it into $\mathrm{Cov}(\bm{\chi},t;\bm{\chi},0) = \innerprod{\bm{\chi}}{e^{tL}\bm{\chi}}_{\bm{\pi}}$, we obtain the normalized autocovariance as
\begin{align}
    \frac{\mathrm{Cov}(\bm{\chi},t;\bm{\chi},0)}
    {\mathrm{Var}_\mathrm{st}(\bm{\chi})}
    =e^{-4\Gamma_0t}
    \cos(4\Gamma_0\tanh(\mathcal{F}/8)t). \label{eq:normalized_autocovariance}
\end{align}
Note that its time integral equals $\tau^\mathrm{int}_\mathrm{st}$.
The acceleration therefore results from oscillatory cancellation, whereas the exponential decay rate remains unchanged.

The thermodynamic bounds on the acceleration of self-averaging given by Eqs.~\eqref{eq:speed_limit}
and~\eqref{eq:bound_bottleneck} are illustrated as follows.
We first verify Eq.~\eqref{eq:bound_bottleneck} analytically.
For the uniform system, the relation $\mathcal{F} = \mathcal{F}_\mathrm{s} = \mathcal{F}_\mathrm{f}$ enables us to rewrite Eqs.~\eqref{eq:mixing_rate_example} and~\eqref{eq:epr_example} as $\kappa_\mathrm{eq} = 8\Gamma_0$ and $\dot{\Sigma}_\mathrm{st} = \Gamma_0\mathcal{F}\tanh(\mathcal{F}/8)$, respectively.
Combining these expressions with
$\tau^\mathrm{int}_\mathrm{eq}=1/(4\Gamma_0)$
and the expression for $\tau^\mathrm{int}_\mathrm{st}$
derived above, we obtain
\begin{align}
    \tau^\mathrm{int}_\mathrm{eq}
    -\tau^\mathrm{int}_\mathrm{st}
    &=
    \frac{\tanh^2(\mathcal{F}/8)}
    {4\Gamma_0(1+\tanh^2(\mathcal{F}/8))}
    \notag\\
    &\leq
    \frac{(\mathcal{F}/8)\tanh(\mathcal{F}/8)}
    {4\Gamma_0(1+\tanh^2(\mathcal{F}/8))}=
    \frac{\kappa_\mathrm{eq}
    (\tau^\mathrm{int}_\mathrm{eq})^2}{4}
    \tau^\mathrm{int}_\mathrm{st}\dot{\Sigma}_\mathrm{st},
    \label{eq:bound_bottleneck_example}
\end{align}
where the inequality follows from $\tanh x\leq x$ for $x\geq0$.
This verifies Eq.~\eqref{eq:bound_bottleneck} for the uniform system.
Since $\tanh x=x-x^3/3+o(x^4)$ as $x\to0$, the bound is tight to leading order near equilibrium ($\mathcal{F}\to0$), and Eq.~\eqref{eq:bound_bottleneck} asymptotically saturates.
In the opposite limit, $\mathcal{F}\to\infty$,
the left-hand side approaches its supremum ($1/(8\Gamma_0)$), whereas the EPR diverges.
Consequently, the bound becomes increasingly loose
far from equilibrium.

We then numerically illustrate Eq.~\eqref{eq:speed_limit} in Fig.~\ref{fig:example}(b).
Dividing both sides by $\tau_\mathrm{st}(\bm{\chi})$, we rewrite the bound as
\begin{align}
    \frac{\tau_\mathrm{eq}(\bm{\chi})}{\tau_\mathrm{st}(\bm{\chi})} - 1 \leq
    \frac{\kappa_\mathrm{eq}}{4}(\tau^\mathrm{int}_\mathrm{eq})^2\dot{\Sigma}_\mathrm{st} = \frac{\mathcal{F}}{8}\tanh\frac{\mathcal{F}}{8}. \label{eq:bound_incremental_example}
\end{align}
Note that the supremum of the left-hand side is given by $\sup_{\bm{\chi}\in H\setminus\{\bm{0}\}}\tau_\mathrm{eq}(\bm{\chi})/\tau_\mathrm{st}(\bm{\chi}) - 1 = \tanh^2(\mathcal{F}/8)$ (see Appendix~\ref{app:uniform_system}).
In Fig.~\ref{fig:example}(b), each dot shows the left-hand side of Eq.~\eqref{eq:bound_incremental_example} for an independently sampled pair $(\mathcal{F}, \bm{\chi})$: $\mathcal{F}$ is sampled uniformly from $[0, 16]$, and the components of $\bm{\chi}$ are independently sampled from the standard normal distribution.
Note that there are $10^4$ dots in total.
We also plot the attainable supremum $\tanh^2(\mathcal{F}/8)$ and the upper bound in Eq.~\eqref{eq:bound_incremental_example}.
All the dots lie below the bound, which confirms Eq.~\eqref{eq:bound_incremental_example}.
The bound is tight to leading order near equilibrium ($\mathcal{F}\to0$), whereas it becomes increasingly loose as $\mathcal{F}$ increases.

\subsection{Inference of the EPR}
\label{subsec:inference_epr}

\begin{figure}
    \centering
    \includegraphics[width=\linewidth]{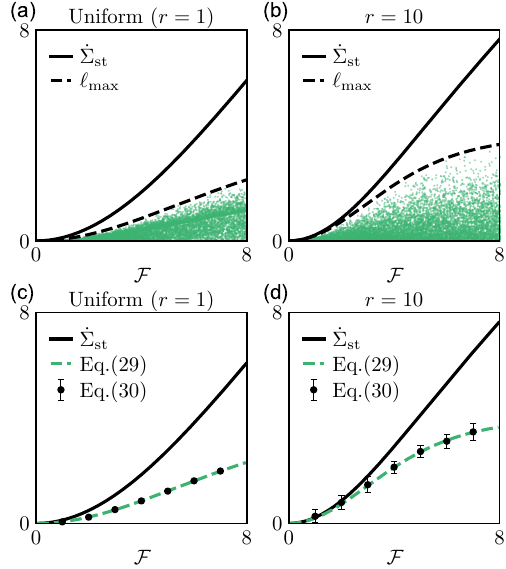}
    \caption{%
    Numerical demonstration of Eqs.~\eqref{eq:lower_bound_EPR} and~\eqref{eq:estimator_EPR} for the uniform system ($r = 1$; left column) and a non-uniform system ($r = 10$; right column) with $\Gamma_0 = 1$.
    (a), (b)~Equation~\eqref{eq:lower_bound_EPR}.
    The black curves show the EPR $\dot{\Sigma}_\mathrm{st}$.
    Each green dot shows the right-hand side of Eq.~\eqref{eq:lower_bound_EPR} maximized with respect to $\bm{\chi}$ for a randomly sampled observable $\bm{\phi}$ and a randomly sampled affinity $\mathcal{F} \in [0, 8]$. There are $10^4$ dots in each panel.
    The black dashed curves show $\ell_\mathrm{max}$, the maximum of the right-hand side over both $\bm{\phi}$ and $\bm{\chi}$.
    (c), (d)~Equation~\eqref{eq:estimator_EPR} for $\bm{\phi} = \bm{\chi} = (1, 1, -1, -1)^\top/2$.
    The black curves show the EPR, and the green dashed curves show the right-hand side of Eq.~\eqref{eq:lower_bound_EPR} for these observables, which corresponds to the $\tau \to \infty$ limit of the right-hand side of Eq.~\eqref{eq:estimator_EPR}.
    The black dots show the right-hand side of Eq.~\eqref{eq:estimator_EPR} obtained from Monte Carlo simulations with $\tau = 10^3\times\tau_\mathrm{st}(\bm{\chi})$;
    the dots and error bars represent the mean and the standard deviation over $20$ independent estimates, each of which is computed from $5 \times 10^4$ stationary trajectories.}
    \label{fig:inference}
\end{figure}

Here, we numerically demonstrate Eqs.~\eqref{eq:lower_bound_EPR} and~\eqref{eq:estimator_EPR} for the unicyclic model with $r \geq 1$, which is not necessarily uniform.

Figures~\ref{fig:inference}(a) and (b) show Eq.~\eqref{eq:lower_bound_EPR} for $r = 1$ and $r = 10$, respectively.
The black curves represent the EPR, and the green dots represent the right-hand side of Eq.~\eqref{eq:lower_bound_EPR}.
Each dot is obtained as follows: the components of $\bm{\phi}$ are independently sampled from the standard normal distribution and $\mathcal{F}$ is sampled uniformly from $[0, 8]$; then, the right-hand side is maximized with respect to $\bm{\chi}$.
All the dots lie below the EPR, which confirms Eq.~\eqref{eq:lower_bound_EPR}.
The black dashed curves show the maximum value of the right-hand side of Eq.~\eqref{eq:lower_bound_EPR} over both observables,
\begin{align}
    &\ell_\mathrm{max} \coloneqq \notag\\ &\max_{\bm{\phi} \in{H}\setminus\{\bm{0}\}, \bm{\chi} \in{H}\setminus\{\bm{0}\}}\frac{4}{(\Delta[\bm{\phi}])^2}\left(\frac{\mathrm{Cov}_\mathrm{st}(\bm{\chi}, \bm{\phi})^2}{\tau_\mathrm{st}(\bm{\chi})\mathrm{Var}_\mathrm{st}(\bm{\chi})} - D_\mathrm{st}(\bm{\phi})\right).
\end{align}
Numerically, we find that this maximum is attained at $\bm{\phi} = \bm{\chi} = (1, 1, -1, -1)^\top/2$ for both $r = 1$ and $r = 10$.
We observe that Eq.~\eqref{eq:lower_bound_EPR} is tighter for the non-uniform system ($r > 1$) than for the uniform system ($r = 1$), particularly near equilibrium.

Figures~\ref{fig:inference}(c) and (d) show the estimator [Eq.~\eqref{eq:estimator_EPR}] for $\bm{\phi} = \bm{\chi} = (1, 1, -1, -1)^\top/2$, evaluated from Monte Carlo simulations with the observation time $\tau = 10^3\,\tau_\mathrm{st}(\bm{\chi})$.
For $\mathcal{F} \geq 3$, the estimates agree with the green dashed curves and lie below the EPR within the error bars.
For $\mathcal{F} \leq 2$, however, the estimates for $r = 10$ exceed the EPR.
This is because Eq.~\eqref{eq:estimator_EPR} holds only asymptotically for $\tau \gg \tau_\mathrm{st}(\bm{\chi})$:
at finite $\tau$, the estimator deviates from its asymptotic value, and this deviation remains finite as $\mathcal{F} \to 0$, whereas the EPR vanishes.
In addition, estimating the variance from a finite sample of trajectories introduces statistical fluctuations, and the resulting estimate may deviate from the true value.
Therefore, inferring the EPR near equilibrium requires a longer observation time.

\section{Summary and Discussion}
\label{sec:discussion}
We characterized the acceleration of self-averaging in Markov jump processes and derived thermodynamic bounds on the acceleration relative to a reference equilibrium process. We use the integrated correlation time to quantify the timescale of self-averaging of observables.
The variational formula in Sec.~\ref{subsec:variational_formula} applies to any finite irreducible rate matrix and requires neither detailed balance nor diagonalizability.
This formula is a counterpart to the formulation for overdamped Langevin systems~\cite{dechant2023thermodynamic} and is related to variational principles for the asymptotic variance of general Markov processes~\cite{huang2023variational}.
The bounds in Sec.~\ref{subsec:connection_eigenvalues} relate the intrinsic correlation time to the eigenvalues of $L$ and its self-adjoint part $L_\mathrm{s}$ [Eqs.~\eqref{eq:spectral_gap} and~\eqref{eq:lower_bound}]. 

The variational formula also recovers the reduction of correlation time (asymptotic variance) by breaking detailed balance~\cite{duncan2016variance, kaiser2017acceleration}.
When the steady-state distribution $\bm{\pi}$ and $L_\mathrm{s}$ are fixed, adding a skew-adjoint component $L_\mathrm{a}$ cannot increase the correlation time of any observable [Eq.~\eqref{eq:acceleration_self}].
Here, fixing $L_\mathrm{s}$ preserves the diffusivity of every observable; thus, the effect of purely diffusive motion is isolated from changes in short-time fluctuations.
For normal $L$, modes whose eigenvalues have non-zero imaginary parts reduce the correlation time through oscillation [Eq.~\eqref{eq:correlation_normal}].
The four-state example makes this mechanism clear: self-averaging accelerates while the exponential decay rate remains unchanged [Eq.~\eqref{eq:normalized_autocovariance}]. 

The thermodynamic bounds quantify the dissipation required for the acceleration of self-averaging.
Equation~\eqref{eq:bound_bottleneck} bounds the reduction in the intrinsic correlation time by the entropy production over the correlation time ($\tau^\mathrm{int}_\mathrm{st}\dot{\Sigma}_\mathrm{st}$) multiplied by a kinetic coefficient ($\kappa_\mathrm{eq}(\tau^\mathrm{int}_\mathrm{eq})^2/4$) determined solely by the reference equilibrium system.
Thus, for a fixed reference system, a strict acceleration requires positive entropy production.
Note that increasing dissipation does not guarantee further acceleration.
In the four-state model, the improvement saturates as the cycle affinity increases, whereas the EPR diverges (Sec.~\ref{subsec:uniform_system}).
For the same model, Eq.~\eqref{eq:bound_bottleneck_example} is tight to leading order near equilibrium.

In this study, we expressed the correlation time in terms of the Drazin inverse. Previous applications of the Drazin inverse in stochastic thermodynamics include Refs.~\cite{mandal2016analysis,sawchuk2026global, khodabandehlou2024poisson,aslyamov2026integrated}. In particular, Ref.~\cite{aslyamov2026integrated} uses the Drazin inverse to derive a thermodynamic bound relating cycle affinities to the reduction in correlation time. Our results offer a complementary perspective by relating the acceleration of self-averaging to the steady-state entropy production rate. Both studies employ a similar mathematical framework to characterize how breaking detailed balance reduces correlation times. This shared mathematical structure makes the connection between our work and Ref.~\cite{aslyamov2026integrated} interesting.

Our results involve the mixing rate $\kappa_\mathrm{eq}$, which was introduced in Ref.~\cite{kolchinsky2024thermodynamic} to relate relaxation dynamics to the steady-state entropy production rate. A related application of this quantity can be found in Ref.~\cite{auconi2026information}. Here, we use $\kappa_\mathrm{eq}$ to connect the acceleration of self-averaging to steady-state dissipation. Therefore, it may be a universally useful concept to discuss thermodynamic bounds for the relaxation. In this study, we also derive thermodynamic bounds without explicit dependence on $\kappa_\mathrm{eq}$. These results suggest that the bounds obtained in previous studies may also admit formulations that do not explicitly involve $\kappa_\mathrm{eq}$.

The decomposition of the backward Kolmogorov generator into self-adjoint and skew-adjoint parts, which we used to derive our results, may also be applied to systems beyond Markov jump processes. Extending our results to underdamped Langevin systems would require accounting for both the degeneracy of the dissipative part and the odd parity of momentum under time reversal. In particular, reversible Hamiltonian motion contributes to the skew-adjoint part even at equilibrium, so this part cannot be directly identified with dissipation ~\cite{spinney2012entropy}. Extensions to Markovian open quantum systems are also of interest~\cite{yoshimura2025force}. Such extensions would require specifying an inner product induced by the stationary density operator and the corresponding notion of quantum detailed balance~\cite{fagnola2010two, tong2026interplay}.

Our approach is one of several methods developed to infer the EPR from short time series or limited statistical information. Such methods offer alternatives to general approaches based on trajectory time-reversal asymmetry~\cite{roldan2010estimating}. For example, inference based on thermodynamic uncertainty relations~\cite{barato2015thermodynamic,horowitz2020thermodynamic, li2019quantifying, manikandan2020inferring, otsubo2020estimating,stutzer2026stochastic} has been extended through a variational representation of the Kullback–Leibler divergence to incorporate higher-order fluctuations, yielding bounds that remain valid under arbitrarily strong nonequilibrium conditions~\cite{kim2020learning, otsubo2022estimating, aguilera2026inferring}. Low-order correlations can provide accurate estimates in the weakly nonequilibrium regime, whereas higher-order correlations become important when nonequilibrium effects are strong. Because the original analysis of the correlation-based inference~\cite{dechant2023thermodynamic} was restricted to overdamped Langevin systems, its usefulness for EPR inference had been assessed only in the effectively weakly nonequilibrium regime, in the sense discussed above. Our results for Markov jump processes demonstrate that the bound can become substantially looser as nonequilibrium effects grow stronger. Improving the quantitative accuracy of these estimates in strongly nonequilibrium regimes may therefore require incorporating higher-order correlation functions or deriving stronger bounds. 
For example, inference based on cross-correlation asymmetry can involve cross-correlations~\cite{raux2026lower, bao2025measuring}, which may be more demanding to estimate than the quantities used in our approach. 
Determining which forms of thermodynamic bounds are most useful for EPR inference, taking into account both their tightness across different nonequilibrium regimes and the accessibility of the required statistics, is therefore an important direction for future work.

\begin{acknowledgments}
S. I. thanks Andrea Auconi for valuable discussions on thermodynamic bounds. Y. M. is supported by JST SPRING Grant No. JPMJSP2108. S. I. is supported by JSPS KAKENHI Grants No. JP23K22412, No. JP23H00467, and No. JP25K24775; JST ERATO Grant No. JPMJER2302; and the UTEC-UTokyo FSI Research Grant Program.
\end{acknowledgments}

\section*{AI Use Disclosure}
During the preparation of this manuscript, the authors used Gemini 3.1 Pro, Gemini 4 Neon, ChatGPT (GPT-6.3 Astra), and Claude Opus 5.6 to assist in drafting explanatory text, checking intermediate calculations, and performing auxiliary algebraic manipulations. Claude Opus 5.6 was also used to assist in developing code for the numerical computations. The authors directed the use of these tools based on their own outlines, equations, and specifications. They independently verified the calculations and factual claims, reviewed and validated the code used in this study, and edited the final text to ensure scientific accuracy. The authors take full responsibility for the content of the manuscript.

\appendix

\section{Nonnegativity of the quadratic forms associated with $-L$ and $-L^+$}
\label{app:proof_non-negativity}
We prove that the quadratic forms associated with $-L$ and $-L^+$ are nonnegative for real vectors.
We first show $\innerprod{\bm{x}}{-L\bm{x}}_{\bm{\pi}} \geq 0$ for any $\bm{x} \coloneqq (x_1, \ldots, x_N)^\top\in\mathbb{R}^N$.
This can be shown as follows:
\begin{align}
    \innerprod{\bm{x}}{-L\bm{x}}_{\bm{\pi}} 
    &= -\bm{x}^\top\Pi(\bm{\pi})R^\top\bm{x} \notag\\
    &= -\sum_{i, j, \nu}x_i\pi_iR^{(\nu)}_{ji}x_j \notag\\
    &= \frac{1}{2}\sum_{i, j, \nu|i \neq j}\pi_iR^{(\nu)}_{ji}(x_i - x_j)^2 \geq 0. \label{eq:positive_semidefiniteness}
\end{align}
Here, we used the conditions $\sum_{j}R^{(\nu)}_{ji} = 0$ and $\sum_{i, \nu}\pi_iR^{(\nu)}_{ji} = 0$. To obtain the inequality, we used $\pi_i >0$ and $R^{(\nu)}_{ji} \geq 0$ for $i \neq j$.
Since $\pi_i>0$ for all $i$ and the rate matrix $R$ is irreducible, the equality $\innerprod{\bm{x}}{-L\bm{x}}_{\bm{\pi}} = 0$ holds if and only if $x_1 = x_2 = \cdots = x_N$, i.e., $\bm{x}\propto \bm{1}$.

Next, we show that $\innerprod{\bm{x}}{-L^+\bm{x}}_{\bm{\pi}} \geq 0$ for any $\bm{x}\in\mathbb{R}^N$.
The Drazin inverse $L^+$ is defined as the unique matrix that satisfies the following three properties: $L^+L = LL^+$, $L^+LL^+ = L^+$, and $LL^+L = L$.
Here, we mention that the Drazin index of $L$ is $1$, i.e., ${\rm rank}(L)={\rm rank}(L^2)$ where ${\rm rank}(L)$ is the rank of $L$. As follows, we confirm this fact. If $L^2 \boldsymbol{x} =0$, $L \boldsymbol{x} =c \boldsymbol{1}$ with a constant $c (\in \mathbb{R})$ because $\mathrm{ker}(L)=\mathrm{span}\{\bm{1}\}=\{ c\bm{1}| c\in \mathbb{R}\}$ where $\mathrm{ker}(L)$ is the kernel of $L$. The conditions $\boldsymbol{\pi}^{\top} L = \boldsymbol{0}^{\top}$ and $\boldsymbol{1}^{\top} \boldsymbol{\pi}= 1$ imply that $c=c \boldsymbol{\pi}^{\top}\boldsymbol{1}=\boldsymbol{\pi}^{\top} L \boldsymbol{x}=0$. Therefore, ${\rm ker}(L)={\rm ker}(L^2)$, which implies that the Drazin index of $L$ is $1$. We now have the following equalities:
\begin{align}
    L^+\bm{1} = L^+LL^+\bm{1} = (L^+)^2L\bm{1} = \bm{0}
\end{align}
and
\begin{align}
    \bm{\pi}^\top L^+ = \bm{\pi}^\top L^+LL^+ = \bm{\pi}^\top L(L^+)^2 = \bm{0}^{\top}.
\end{align}
These identities provide the expression of the identity matrix $I$ using the Drazin inverse $L^+$. 
Let $\mathrm{im}(L^+)$ be the image of $L^+$.
Any vector $\bm{y} \in \mathrm{im}(L^+)$ can be written as $\bm{y} = L^+\bm{z}$, which yields $\innerprod{\bm{1}}{\bm{y}}_{\bm{\pi}} = \bm{1}^\top \Pi(\bm{\pi})L^+ \bm{z} = \bm{\pi}^\top L^+\bm{z} = 0$. Thus, any vector in $\mathrm{im}(L^+)$ is orthogonal to $\bm{1}$ with respect to $\innerprod{\cdot}{\cdot}_{\bm{\pi}}$.
Consequently, any $\bm{x}\in\mathbb{R}^N$ can be decomposed into components in $\mathrm{im}(L)$ and $\mathrm{ker}(L)$ as $\bm{x} = LL^+\bm{x} + (\bm{\pi}^\top\bm{x})\bm{1}$. This is because $L(\bm{x} - LL^+\bm{x})=\bm{0}$ and thus $\bm{x} - LL^+\bm{x} = c'\boldsymbol{1} (\in {\rm ker}(L))$ with a constant $c' (\in \mathbb{R})$, where $c'$ is given by $ c' = c' \boldsymbol{\pi}^{\top}\boldsymbol{1}=\boldsymbol{\pi}^{\top}(\bm{x} - LL^+\bm{x} )=\boldsymbol{\pi}^{\top} \bm{x}$. Therefore, $\bm{x} = LL^+\bm{x} + (\bm{\pi}^\top\bm{x})\bm{1}$ is obtained, and this relation implies $I = LL^+ + \bm{1}\bm{\pi}^\top$~\cite{mandal2016analysis}. Using this expression of the identity matrix $I$, we obtain
\begin{align}
    &\innerprod{\bm{x}}{-L^+\bm{x}}_{\bm{\pi}} \notag\\
    &= \innerprod{LL^+\bm{x} + (\bm{\pi}^\top\bm{x})\bm{1}}{-L^+(LL^+\bm{x} + (\bm{\pi}^\top\bm{x})\bm{1})}_{\bm{\pi}} \notag\\
    &= \innerprod{L(L^+\bm{x})}{-L^+\bm{x}}_{\bm{\pi}}= \innerprod{L^+\bm{x}}{-L(L^+\bm{x})}_{\bm{\pi}} \geq 0. \label{eq:positive_semidefiniteness2}
\end{align}
The second equality holds because $L^+\bm{1} = \bm{0}$, $L^+L L^+=L^+$ and $\bm{y} \in \mathrm{im}(L^+)$ is orthogonal to $\bm{1}$.
The last inequality is due to $L^+\bm{x}\in\mathbb{R}^N$ and Eq.~\eqref{eq:positive_semidefiniteness}.

Finally, we show the equality condition of Eq.~\eqref{eq:positive_semidefiniteness2}.
From Eq.~\eqref{eq:positive_semidefiniteness}, we consider the condition of $\innerprod{\bm{x}}{-L^+\bm{x}}_{\bm{\pi}} =\innerprod{L^+\bm{x}}{-LL^+\bm{x}}_{\bm{\pi}}=0$.
As shown previously, this requires $L^+\bm{x} =c \bm{1}$ with a constant $c (\in \mathbb{R})$. 
Because $c=c \boldsymbol{\pi}^{\top}\bm{1} = \boldsymbol{\pi}^{\top}L^+\bm{x} =0$, we have $L^+\bm{x} = \bm{0}$.
The condition $L^+\bm{x} = \bm{0}$ is equivalent to $\bm{x} \in \mathrm{ker}(L^+)$, which means $\bm{x} \propto \bm{1}$.
Thus, the equality of Eq.~\eqref{eq:positive_semidefiniteness2} holds if and only if $\bm{x} \propto \bm{1}$.

\section{Proof of the variational formula}
\label{app:proof_variational}
We prove the variational formula for the correlation time.
The proof consists of two steps: (i) rewriting the quadratic form $\innerprod{\bm{\chi}}{-L^+\bm{\chi}}_{\bm{\pi}}$ and (ii) applying the Cauchy--Schwarz inequality recursively.

As the first step, we derive the following identity:
\begin{align}
    L^+ +(L^*)^+ = L^+(L + L^*)(L^*)^+.
\end{align}
To show this, we recall the relation $LL^+ = I - \bm{1}\bm{\pi}^\top$ from Appendix~\ref{app:proof_non-negativity}. We first verify that the matrix $L^+L = LL^+$ is self-adjoint with respect to $\innerprod{\cdot}{\cdot}_{\bm{\pi}}$:
\begin{align}
    (L^+L)^* &= \Pi(\bm{\pi})^{-1}\left(I - \bm{1}\bm{\pi}^\top\right)^\top\Pi(\bm{\pi}) \notag\\
    &= I - \Pi(\bm{\pi})^{-1}\bm{\pi}\bm{1}^\top\Pi(\bm{\pi}) \notag\\
    &= I - \bm{1}\bm{\pi}^\top \notag\\
    &= L^+L,
\end{align}
where we used the relations $\Pi(\bm{\pi})^{-1}\bm{\pi} = \bm{1}$ and $\bm{1}^\top\Pi(\bm{\pi}) = \bm{\pi}^\top$.

Next, we recall the relation $L^+LL^+ = L^+$, and take the adjoint of both sides.
For the right-hand side, we observe $(L^+)^* = \Pi(\bm{\pi})^{-1}(L^\top)^+ \Pi(\bm{\pi}) = (\Pi(\bm{\pi})^{-1}L^\top \Pi(\bm{\pi}))^+ = (L^*)^+$. Here, we used the fact that the Drazin inverse commutes with transposition and similarity transformations.
For the left-hand side, exploiting the self-adjointness $(LL^+)^*=(L^+L)^* = L^+L=LL^+$, we evaluate it as $(L^+LL^+)^* = (LL^+)^*(L^+)^* = L^+L(L^*)^+$.
Equating both sides yields $(L^*)^+=L^+L(L^*)^+$.
On the other hand, $L^*(L^*)^+ = L^*(L^+)^* = (L^+L)^* = LL^+$ holds. 
Multiplying this relation by $L^+$ from the left yields $L^+L^*(L^*)^+ = L^+LL^+ = L^+$.
Combining these results, we arrive at the desired identity:
\begin{align}
\label{identityS}
    L^+(L + L^*)(L^*)^+ &= L^+L(L^*)^+ + L^+L^*(L^*)^+ \notag\\
    &= (L^*)^+ + L^+.
\end{align}

To simplify subsequent calculations, we introduce the matrix $M_s=((L^*)^+ + L^+)/2= ((L^+)^* + L^+)/2$, which is the self-adjoint component of $L^+$, i.e.,  $M_s=M_s^*$.
Because $\bm{\pi}^\top L^+ = \bm{0}^{\top}$, $\bm{\pi}^\top M_s=\bm{\pi}^\top L^+(L + L^*)(L^*)^+ /2 = \bm{0}^{\top}$ is satisfied. Because $L^+ \bm{1}=\bm{0}$ and $(L^+)^* \bm{1}= \Pi(\bm{\pi})^{-1}(L^+)^\dagger \Pi(\bm{\pi})\bm{1}=\Pi(\bm{\pi})^{-1}(\boldsymbol{\pi}^{\top}L^+)^\dagger = \bm{0}$, we also have $M_s\boldsymbol{1}= [(L^+)^* \bm{1}+L^+ \bm{1} ]/2= \bm{0}$. For any $\bm{x} \in \mathbb{R}^N$, $\innerprod{\bm{x}}{-L^+\bm{x}}_{\bm{\pi}}$ can be rewritten as
\begin{align}
    \innerprod{\bm{x}}{-L^+\bm{x}}_{\bm{\pi}} 
    &= \innerprod{\bm{x}}{-M_s\bm{x}}_{\bm{\pi}}, \label{eq:symmetrized_quadratic} 
\end{align}
where we used the fact that the Drazin inverse of a real matrix is also real.
Therefore, $\innerprod{\bm{x}}{-M_s\bm{x}}_{\bm{\pi}} = \innerprod{\bm{x}}{-L^+\bm{x}}_{\bm{\pi}} =0$ is satisfied if and only if $\bm{x} \propto \bm{1}$. These facts imply that ${\rm ker}(M_s) = \mathrm{span}\{\bm{1}\}$. Based on the above, we can obtain the representation of the identity matrix $I$ using $M_s$ in the same way as when using $L$. Because $M_s(\bm{x} - M_sM_s^+\bm{x})=\bm{0}$ for any $\bm{x} \in \mathbb{R}^N$, $(I  - M_sM_s^+)\bm{x} = c'\boldsymbol{1} (\in {\rm ker}(M_s))$ with a constant $c' (\in \mathbb{R})$, where $c'$ is given by $ c' = c' \boldsymbol{\pi}^{\top}\boldsymbol{1}=\boldsymbol{\pi}^{\top}(\bm{x} - M_sM_s^+\bm{x} )=\boldsymbol{\pi}^{\top} \bm{x}$. Therefore, $\bm{x} = M_sM_s^+\bm{x} + (\bm{\pi}^\top\bm{x})\bm{1}$ is obtained, and this relation implies $I =M_s M_s^+ + \bm{1}\bm{\pi}^\top$. Combining this with $I = LL^+ + \bm{1}\bm{\pi}^\top$ yields $M_s M_s^+ = LL^+$. Because the Drazin inverse commutes with similarity transformation, $M_s^+$ is also self-adjoint, i.e., $M_s^+ = (M_s^+)^*$.

We now consider the inequality for $\innerprod{\bm{\chi}}{-L^+\bm{\chi}}_{\bm{\pi}} = \innerprod{\bm{\chi}}{-M_s\bm{\chi}}_{\bm{\pi}}$ where $\bm{\chi}$ satisfies $\bm{\pi}^\top\bm{\chi} = \bm{0}$.
Since $\innerprod{\bm{x}}{-M_s\bm{y}}_{\bm{\pi}}$ defines a semi-inner product between $\bm{x}$ and $\bm{y}$, applying the Cauchy--Schwarz inequality yields 
\begin{align}
\innerprod{\bm{\chi}}{M_s M_s^+\bm{\phi}}_{\bm{\pi}}^2 \leq \innerprod{\bm{\chi}}{-M_s\bm{\chi}}_{\bm{\pi}} \innerprod{-M_s^+\bm{\phi}}{M_sM_s^+\bm{\phi}}_{\bm{\pi}},
\end{align}
for any vector $\bm{\phi}\in\mathbb{R}^N$.
Because $\bm{\pi}^{\top} \bm{\chi} =\bm{0}$, the term $\innerprod{\bm{\chi}}{M_s M_s^+\bm{\phi}}_{\bm{\pi}}^2$ is calculated as $\innerprod{\bm{\chi}}{M_s M_s^+\bm{\phi}}_{\bm{\pi}}^2 = \innerprod{\bm{\chi}}{(I-\bm{1}\bm{\pi}^\top)\bm{\phi}}_{\bm{\pi}}^2 = \innerprod{\bm{\chi}}{\bm{\phi}}_{\bm{\pi}}^2$.
Because $M_s^+ = (M_s^+)^*$, the term $\innerprod{-M_s^+\bm{\phi}}{M_s M_s^+\bm{\phi}}_{\bm{\pi}}$ is also calculated as $\innerprod{-M_s^+\bm{\phi}}{M_s M_s^+\bm{\phi}}_{\bm{\pi}}= \innerprod{\bm{\phi}}{-M_s^+ M_s M_s^+\bm{\phi}}_{\bm{\pi}} = \innerprod{\bm{\phi}}{- M_s^+\bm{\phi}}_{\bm{\pi}}$. Using the expression in Eq.~\eqref{identityS} and $2 (2 M_s)^+=M_s^+$, we obtain
\begin{align}
&\innerprod{\bm{\chi}}{-L^+\bm{\chi}}_{\bm{\pi}} \geq \frac{\innerprod{\bm{\chi}}{\bm{\phi}}^2_{\bm{\pi}}}{\innerprod{\bm{\phi}}{-2\left(L^+(L + L^*)(L^*)^+\right)^+\bm{\phi}}_{\bm{\pi}}},
\end{align}
for any nonzero $\bm{\phi} \in\mathbb{R}^N$ not proportional to $\bm{1}$.
The condition for equality in the original Cauchy--Schwarz inequality is  $M_s^+\bm{\phi} = a\bm{\chi}$ for some $a \in\mathbb{R}$ with $a\neq 0$. Because $M_s^+ \bm{1}=(M_s^+)^2M_s \bm{1}=\bm{0}$, $M_sM_s^+ =M_s^+M_s = I- \bm{1} \bm{\pi}^{\top}$ and $\bm{\pi}^{\top}\bm{\chi} =\bm{0}$, equality holds if and only if $\bm{\phi} = a(L^+(L + L^*)(L^*)^+)\bm{\chi}/2 + b\bm{1}$ for some $a \in \mathbb{R}$ and  $b\in\mathbb{R}$ with $a\neq 0$. 
Therefore, we can express $\innerprod{\bm{\chi}}{-L^+\bm{\chi}}_{\bm{\pi}}$ in the following variational form:
\begin{align}
    &\innerprod{\bm{\chi}}{-L^+\bm{\chi}}_{\bm{\pi}} \nonumber\\
    &= \sup_{\bm{\phi}\in H \setminus \{ \bm{0}\}}\left\{\frac{\innerprod{\bm{\chi}}{\bm{\phi}}^2_{\bm{\pi}}}{\innerprod{\bm{\phi}}{-2\left(L^+(L + L^*)(L^*)^+\right)^+\bm{\phi}}_{\bm{\pi}}}\right\}, \label{eq:precursor_variational} 
\end{align}
where $H$ is defined as ${H} \coloneqq \{\bm{x} \in \mathbb{R}^N \mid \bm{\pi}^\top \bm{x} = 0\}$.

Next, we simplify the matrix appearing in the denominator of Eq.~\eqref{eq:precursor_variational}:
\begin{align}
    &2\left(L^+(L + L^*)(L^*)^+\right)^+ \notag\\
    &= 2L^*(L + L^*)^+L \notag\\
    &= (L_\mathrm{s} - L_\mathrm{a})L^+_\mathrm{s}(L_\mathrm{s} + L_\mathrm{a}) \notag\\
    &= L_\mathrm{s}L^+_\mathrm{s}L_\mathrm{s} + L_\mathrm{s}L^+_\mathrm{s}L_\mathrm{a} -L_\mathrm{a}L^+_\mathrm{s}L_\mathrm{s} - L_\mathrm{a}L^+_\mathrm{s}L_\mathrm{a} \notag\\
    &= L_\mathrm{s} - L_\mathrm{a}L^+_\mathrm{s}L_\mathrm{a} \notag\\
    &= L_\mathrm{s} + L^*_\mathrm{a}L^+_\mathrm{s}L_\mathrm{a}. \label{eq:expansion_drazin} 
\end{align}
Since $L$, $L^*$, and $L+L^*$ share the same kernel $\mathrm{span}\{\bm{1}\}$ and leave $H$ invariant, their Drazin inverses act as ordinary inverses on $H$ and vanish on $\mathrm{span}\{\bm{1}\}$.
Thus, the usual rule for inverting a product applies on $H$, which justifies the second line.
To obtain the fifth line, we used the identity $L_\mathrm{s}L^+_\mathrm{s}L_\mathrm{a} = L_\mathrm{a}L^+_\mathrm{s}L_\mathrm{s} = L_\mathrm{a}$.
This identity can be shown as follows.
Noting that $L\bm{1} = \bm{0}$, $L^*\bm{1} = \Pi(\bm{\pi})^{-1}R\Pi(\bm{\pi})\bm{1} = \Pi(\bm{\pi})^{-1}R\bm{\pi} = \bm{0}$, $\bm{\pi}^\top L = \bm{0}^\top$, and $\bm{\pi}^\top L^* = \bm{\pi}^\top \Pi(\bm{\pi})^{-1}R\Pi(\bm{\pi}) = \bm{0}^\top$, we have
\begin{align}
    L_\mathrm{s}\bm{1} = \bm{0},\quad L_\mathrm{a}\bm{1} = \bm{0},\quad \bm{\pi}^\top L_\mathrm{s} = \bm{0}^\top,\quad \bm{\pi}^\top L_\mathrm{a} = \bm{0}^\top.
\end{align}
Because $\innerprod{\bm{x}}{-L_s\bm{x}}_{\bm{\pi}}  = \innerprod{\bm{x}}{-L\bm{x}}_{\bm{\pi}}$, $\innerprod{\bm{x}}{-L_s\bm{x}}_{\bm{\pi}}=0$ is satisfied if and only if $\bm{x} \propto \bm{1}$. These facts imply ${\rm ker}(L_s)=\mathrm{span}\{\bm{1}\}$. Just as with $L$, we can obtain a representation of the identity matrix $I$ using $L_s$. Because $L_s(\bm{x} - L_s (L_s)^+\bm{x})=\bm{0}$ for any $\bm{x} \in \mathbb{R}^N$, $(I  - L_s L_s^+)\bm{x} = c'\boldsymbol{1} (\in {\rm ker}(L_s))$ with a constant $c' (\in \mathbb{R})$, where $c'$ is given by $ c' = c' \boldsymbol{\pi}^{\top}\boldsymbol{1}=\boldsymbol{\pi}^{\top}(\bm{x} - L_s L_s^+\bm{x} )=\boldsymbol{\pi}^{\top} \bm{x}$. Therefore, $\bm{x} = L_s L_s^+\bm{x} + (\bm{\pi}^\top\bm{x})\bm{1}$ is obtained, and this relation implies $I = L_s L_s^+ + \bm{1}\bm{\pi}^\top$.
Applying this relation to $L_\mathrm{a}$ gives
\begin{align}
    L_\mathrm{s}L^+_\mathrm{s}L_\mathrm{a} = L_\mathrm{a},\quad L_\mathrm{a}L^+_\mathrm{s}L_\mathrm{s} = L_\mathrm{a},
\end{align}
which cancels the cross terms in Eq.~\eqref{eq:expansion_drazin}. We note that Eq.~\eqref{eq:expansion_drazin} is analogous to the formula used in Ref.~\cite{duncan2016variance}.

Finally, combining Eqs.~\eqref{eq:precursor_variational} and~\eqref{eq:expansion_drazin} yields
\begin{align}
    &\innerprod{\bm{\chi}}{-L^+\bm{\chi}}_{\bm{\pi}} \notag\\
    &= \sup_{\bm{\phi}\in H \setminus \{ \bm{0}\}}\left\{\frac{\innerprod{\bm{\chi}}{\bm{\phi}}^2_{\bm{\pi}}}{\innerprod{\bm{\phi}}{-L_\mathrm{s}\bm{\phi}}_{\bm{\pi}} + \innerprod{L_\mathrm{a}\bm{\phi}}{-L^+_\mathrm{s}L_\mathrm{a}\bm{\phi}}_{\bm{\pi}}}\right\}. \label{eq:second_precursor} 
\end{align}
To evaluate the second term in the denominator, we use the property of the Drazin inverse $-L^+_\mathrm{s} = L^+_\mathrm{s}(-L_\mathrm{s})L^+_\mathrm{s}$ and apply the Cauchy--Schwarz inequality with respect to the semi-inner product induced by $-L_\mathrm{s}$:
\begin{align}
    \innerprod{L_\mathrm{a}\bm{\phi}}{-L^+_\mathrm{s}L_\mathrm{a}\bm{\phi}}_{\bm{\pi}} &= \innerprod{L_\mathrm{a}\bm{\phi}}{L^+_\mathrm{s}(-L_\mathrm{s})L^+_\mathrm{s}L_\mathrm{a}\bm{\phi}}_{\bm{\pi}} \notag\\
    &= \innerprod{L^+_\mathrm{s}L_\mathrm{a}\bm{\phi}}{-L_\mathrm{s}(L^+_\mathrm{s}L_\mathrm{a}\bm{\phi})}_{\bm{\pi}} \notag\\
    &\geq \frac{\innerprod{\bm{\psi}}{-L_\mathrm{s}(L^+_\mathrm{s}L_\mathrm{a}\bm{\phi})}^2_{\bm{\pi}}}{\innerprod{\bm{\psi}}{-L_\mathrm{s}\bm{\psi}}_{\bm{\pi}}} \notag\\
    &= \frac{\innerprod{\bm{\psi}}{L_\mathrm{a}\bm{\phi}}^2_{\bm{\pi}}}{\innerprod{\bm{\psi}}{-L_\mathrm{s}\bm{\psi}}_{\bm{\pi}}} 
\end{align}
for any nonzero vector $\bm{\psi}\in\mathbb{R}^N$ not proportional to $\bm{1}$.
Here, we used the self-adjointness $L_s^+ = (L_s^+)^*$ and the identity $L_\mathrm{s}L^+_\mathrm{s}L_\mathrm{a}\bm{\phi} = L_\mathrm{a}\bm{\phi}$.
If $L_\mathrm{a}\bm{\phi}\neq\bm{0}$, equality holds if and only if
$\bm{\psi}=aL_\mathrm{s}^+L_\mathrm{a}\bm{\phi}+b\bm{1}$
for some $a\in \mathbb{R}$ and $b\in\mathbb{R}$ with $a\neq0$.
If $L_\mathrm{a}\bm{\phi}=\bm{0}$, equality holds for every
nonconstant $\bm{\psi}$.
Therefore, taking the supremum over $\bm{\psi}$, we have
\begin{align}
    \innerprod{L_\mathrm{a}\bm{\phi}}{-L^+_\mathrm{s}L_\mathrm{a}\bm{\phi}}_{\bm{\pi}} = \sup_{\bm{\psi}\in{H}\setminus\{\bm{0}\}}
    \left\{
    \frac{\innerprod{\bm{\psi}}{L_\mathrm{a}\bm{\phi}}^2_{\bm{\pi}}}{\innerprod{\bm{\psi}}{-L_\mathrm{s}\bm{\psi}}_{\bm{\pi}}}\right\}.
\end{align}
Substituting this variational form into Eq.~\eqref{eq:second_precursor} and dividing both sides by $\norm{\bm{\chi}}^2_{\bm{\pi}}$ allows us to obtain the desired variational formula [Eq.~\eqref{eq:variational_formula}]. 
To obtain the expression of Eq.~\eqref{eq:variational_formula}, we use the fact that taking the supremum over $\bm{\psi}$ in the denominator is equivalent to taking the infimum over $\bm{\psi}$ of the entire ratio.

\section{Matrix representation of the diffusivity}
\label{app:matrix_representation}

Here, we derive the identity $D_\mathrm{st}(\bm{\phi}) = \innerprod{\bm{\phi}}{-L_\mathrm{s}\bm{\phi}}_{\bm{\pi}}$.
First, the variance is decomposed as
\begin{align}
    &\mathrm{Var}(\phi_{i(\Delta t)} - \phi_{i(0)}) \notag\\
    &= \mathbb{E}\left[(\phi_{i(\Delta t)} - \phi_{i(0)})^2\right] - \left(\mathbb{E}\left[\phi_{i(\Delta t)} - \phi_{i(0)}\right]\right)^2,
\end{align}
where $\mathbb{E}[\cdot]$ denotes the ensemble average.
Each term on the right-hand side is evaluated as follows.
The joint probability of $i(\Delta t) = j$ and $i(0) = i$ under the steady-state distribution at time $0$ is given by $[e^{\Delta tR}]_{ji}\pi_i = [e^{\Delta tR}\Pi(\bm{\pi})]_{ji} = \delta_{ji}\pi_i + [R\Pi(\bm{\pi})]_{ji}\Delta t + o(\Delta t)$, where $o(\Delta t)$ denotes the Landau small o symbol.
Because the constant term vanishes due to $(\phi_j - \phi_i)^2 \delta_{ji} = 0$, the first term evaluates to
\begin{align}
    &\mathbb{E}\left[(\phi_{i(\Delta t)} - \phi_{i(0)})^2\right] \notag\\
    &= \sum_{i, j}(\phi_{j} - \phi_{i})^2[e^{\Delta tR}\Pi(\bm{\pi})]_{ji} \notag\\
    &= \sum_{i, j}(\phi^2_j + \phi^2_i)[R\Pi(\bm{\pi})]_{ji}\Delta t - 2\bm{\phi}^\top R\Pi(\bm{\pi})\bm{\phi}\Delta t + o(\Delta t) \notag\\
    &= - 2\bm{\phi}^\top R\Pi(\bm{\pi})\bm{\phi}\Delta t + o(\Delta t).
\end{align}
To obtain the last line, we used the equalities $\sum_{i, j}\phi^2_jR_{ji}\pi_i = 0$ and $\sum_{i, j}\phi^2_iR_{ji}\pi_i = 0$.
On the other hand, the second term is calculated as
\begin{align}
    \left(\mathbb{E}\left[\phi_{i(\Delta t)} - \phi_{i(0)}\right]\right)^2 
    &= \left(\sum_{i, j}(\phi_{j} - \phi_i)[e^{\Delta tR}\Pi(\bm{\pi})]_{ji}\right)^2 \notag\\
    &= o(\Delta t),
\end{align}
where we used $\sum_{i, j}(\phi_{j} - \phi_i)\delta_{ji}\pi_i = 0$ to obtain the second line.
Combining the above equalities yields 
\begin{align}
    \mathrm{Var}(\phi_{i(\Delta t)} - \phi_{i(0)}) = - 2\bm{\phi}^\top R\Pi(\bm{\pi})\bm{\phi}\Delta t + o(\Delta t).
\end{align}
Dividing both sides by $2\Delta t$ and taking the limit $\Delta t\to 0$ leads to 
$D_\mathrm{st}(\bm{\phi}) = -\bm{\phi}^\top R\Pi(\bm{\pi})\bm{\phi} = \innerprod{\bm{\phi}}{-L\bm{\phi}}_{\bm{\pi}} = \innerprod{\bm{\phi}}{-L_\mathrm{s}\bm{\phi}}_{\bm{\pi}}$.

\section{Proof of Eq.~\eqref{eq:lower_bound}}
\label{app:proof_lower}
We provide the proof of Eq.~\eqref{eq:lower_bound}.

First, the correlation time can be rewritten as
\begin{align}
    \tau_\mathrm{st}(\bm{\chi}) = \frac{\innerprod{\bm{\chi}}{-L^+\bm{\chi}}_{\bm{\pi}}}{\norm{\bm{\chi}}^2_{\bm{\pi}}} = \frac{\innerprod{\bm{\chi}}{-M_\mathrm{s}\bm{\chi}}_{\bm{\pi}}}{\norm{\bm{\chi}}^2_{\bm{\pi}}},
\end{align}
where $M_\mathrm{s} \coloneqq (L^+ + (L^+)^*)/2$ is the self-adjoint component of the Drazin inverse $L^+$.
Note that $M_\mathrm{s}$ is generally distinct from $L^+_\mathrm{s}$, the Drazin inverse of the self-adjoint component of $L$.
Let $\mu^{(\mathrm{s})}_1, \ldots, \mu^{(\mathrm{s})}_N$ be the eigenvalues of $M_\mathrm{s}$, arranged in descending order as $0 = \mu^{(\mathrm{s})}_1 > \mu^{(\mathrm{s})}_2 \geq \cdots \geq \mu^{(\mathrm{s})}_N$.
Indeed, $\innerprod{\bm{x}}{-M_\mathrm{s}\bm{x}}_{\bm{\pi}} \geq 0$ for any $\bm{x}\in\mathbb{R}^N$, and equality holds if and only if $\bm{x} \propto \bm{1}$.
Taking the supremum over all observables $\bm{\chi} \in H\setminus\{\bm{0}\}$ yields
\begin{align}
    \tau^\mathrm{int}_\mathrm{st} = \sup_{\bm{\chi}\in H\setminus\{\bm{0}\}}\frac{\innerprod{\bm{\chi}}{-M_\mathrm{s}\bm{\chi}}_{\bm{\pi}}}{\norm{\bm{\chi}}^2_{\bm{\pi}}} = -\mu^{(\mathrm{s})}_N. \label{eq:correlation_eigenvalue} 
\end{align}

Next, we evaluate $-\mu^{(\mathrm{s})}_N$ using the eigenvalue majorization theorem~\cite{roger1994topics}.
The theorem states the following: Consider $A \in \mathbb{C}^{N\times N}$ and its self-adjoint component $A_\mathrm{s} \coloneqq (A + A^*)/2$. 
Let $(\lambda_1(A), \ldots, \lambda_N(A))$ be the eigenvalues of $A$ ordered such that $\mathrm{Re}(\lambda_1(A)) \geq \cdots \geq \mathrm{Re}(\lambda_N(A))$, and let $(\lambda_1(A_\mathrm{s}), \ldots, \lambda_N(A_\mathrm{s}))$ be the eigenvalues of $A_\mathrm{s}$ ordered such that $\lambda_1(A_\mathrm{s}) \geq \cdots \geq \lambda_N(A_\mathrm{s})$.
Then, the following inequality holds for any $j\in\{1, \ldots, N\}$:
\begin{align}
    \sum^j_{i=1}\mathrm{Re}(\lambda_i(A)) \leq \sum^j_{i=1}\lambda_i(A_\mathrm{s}).
\end{align}

Applying the eigenvalue majorization theorem to $-L^+$ and $-M_\mathrm{s}$, we can complete the proof.
Recall that the eigenvalues of $-L^+$ are $(0, -1/\lambda_2, \ldots, -1/\lambda_N)$.
For $i\in\{2, \ldots, N\}$, let $\rho(\cdot): \{2, \ldots, N\} \to \{2, \ldots, N\}$ be the permutation that satisfies $\mathrm{Re}(-1/\lambda_{\rho(N)}) \geq \cdots \geq \mathrm{Re}(-1/\lambda_{\rho(2)}) > 0$.
Since $-\mu^{(\mathrm{s})}_N \geq \cdots \geq -\mu^{(\mathrm{s})}_2 > 0$ and $-M_\mathrm{s}$ is the self-adjoint component of $-L^+$, the majorization theorem implies $\sum^{j}_{i=0}-\mu^{(\mathrm{s})}_{N - i} \geq \sum^{j}_{i=0}\mathrm{Re}(-1/\lambda_{\rho(N - i)})$ for any $j\in\{0, \ldots, N - 2\}$.
Therefore, evaluating the inequality at $j=0$ yields 
\begin{align}
    -\mu^{(\mathrm{s})}_N \geq \mathrm{Re}\left(-\frac{1}{\lambda_{\rho(N)}}\right) = \max_{i\in\{2, \ldots, N\}}\mathrm{Re}\left(-\frac{1}{\lambda_i}\right).
\end{align}
Combining this inequality with Eq.~\eqref{eq:correlation_eigenvalue} yields Eq.~\eqref{eq:lower_bound}.

\section{Eigenvalues of normal matrices}
\label{app:eigenvalue_normal}
We prove Eq.~\eqref{eq:eigenvalue_normal}.
This equality relies on the following property of normal matrices.
Let $A\in\mathbb{C}^{N\times N}$ be a normal matrix (i.e., $AA^* = A^*A$), and let $(\lambda_1(A), \ldots, \lambda_N(A))$ be its eigenvalues. 
Let $A_\mathrm{s} \coloneqq (A + A^*)/2$ be the self-adjoint component of $A$, with eigenvalues $(\lambda^{(\mathrm{s})}_1, \ldots, \lambda^{(\mathrm{s})}_N)$.
Then, the eigenvalues of $A_\mathrm{s}$ are the real parts of the eigenvalues of $A$.

We prove this property as follows.
The normality with respect to the adjoint $*$ can be transformed to standard normality with respect to the Hermitian conjugate $\dag$ via a similarity transformation.
Specifically, if $A$ satisfies $AA^* = A^*A$, then the transformed matrix $A^\sharp \coloneqq \Pi(\bm{\pi})^{1/2}A\Pi(\bm{\pi})^{-1/2}$ satisfies $A^\sharp(A^\sharp)^\dag = (A^\sharp)^\dag A^\sharp$.
Using this property, we can diagonalize $A^\sharp$ with a unitary matrix $U\in\mathbb{C}^{N\times N}$~\cite{horn2012matrix}:
\begin{align}
    A^\sharp = U\mathrm{diag}(\lambda_1(A), \ldots, \lambda_N(A))U^\dag.
\end{align}
Taking the Hermitian conjugate of both sides gives
\begin{align}
    (A^\sharp)^\dag = U\mathrm{diag}(\overline{\lambda_1(A)}, \ldots, \overline{\lambda_N(A)})U^\dag,
\end{align}
where $\overline{\lambda_i(A)}$ is the complex conjugate of $\lambda_i(A)$.
Furthermore, direct calculation shows that $(A^\sharp)^\dag = (\Pi(\bm{\pi})^{1/2}A\Pi(\bm{\pi})^{-1/2})^\dag = \Pi(\bm{\pi})^{1/2}A^*\Pi(\bm{\pi})^{-1/2}$.
Using these relations, we can diagonalize the similarity transformation of $A_\mathrm{s}$:
\begin{align}
    &\Pi(\bm{\pi})^{1/2}A_\mathrm{s}\Pi(\bm{\pi})^{-1/2} \notag\\ 
    &= \Pi(\bm{\pi})^{1/2}\left(\frac{A + A^*}{2}\right)\Pi(\bm{\pi})^{-1/2} \notag\\
    &=\frac{A^\sharp + (A^\sharp)^\dag}{2} \notag\\
    &= U\mathrm{diag}\left(\mathrm{Re}(\lambda_1(A)), \ldots, \mathrm{Re}(\lambda_N(A))\right)U^\dag.
\end{align}
Because similarity transformations preserve eigenvalues, the eigenvalues of $A_\mathrm{s}$ are given by $\mathrm{Re}(\lambda_i(A))$.

We now apply this property to prove Eq.~\eqref{eq:eigenvalue_normal}.
First, the normality of $L$ immediately yields $\lambda^{(\mathrm{s})}_i = \mathrm{Re}(\lambda_i)$ for any $i\in\{1, \ldots, N\}$.
Additionally, the normality of $L$ implies the normality of its Drazin inverse $L^+$, since $A^+ B^+ = (AB)^+$ holds for any matrices $A$ and $B$ satisfying $AB=BA$, and thus $(L^+)^* L^+ = (L L^*)^+= (L^* L)^+ = L^+ (L^+)^*$.
Since $L^+$ is normal, its self-adjoint component $M_\mathrm{s} = (L^+ + (L^+)^*)/2$ shares its eigenvalues with the real parts of the eigenvalues of $L^+$.
Consequently, $-\mu^{(\mathrm{s})}_N$, which is the largest eigenvalue of $-M_\mathrm{s}$, coincides with the maximum real part of the non-zero eigenvalues of $-L^+$, i.e., $\max_{i\in\{2, \ldots, N\}}\mathrm{Re}(-1/\lambda_i)$.
Recalling $\tau^\mathrm{int}_\mathrm{st} = -\mu^{(\mathrm{s})}_N$ from Eq.~\eqref{eq:correlation_eigenvalue} leads to the equality in Eq.~\eqref{eq:eigenvalue_normal}.

\section{Proof of Eq.~\eqref{eq:bound_incremental}}
\label{app:proof_bound}
We prove Eq.~\eqref{eq:bound_incremental} using the variational formula.
Throughout this appendix, the infimum over $\bm{\phi}$ is restricted to $\bm{\phi}\in H$ satisfying $\langle\bm{\chi},\bm{\phi}\rangle_{\bm{\pi}}\neq 0$.
The inverse correlation time can be expressed as
\begin{align}
    &\frac{1}{\tau_\mathrm{st}(\bm{\chi})} \notag\\
    &=
    \norm{\bm{\chi}}^2_{\bm{\pi}}\inf_{\bm{\phi}\in{H}\setminus\{\bm{0}\}}
    \sup_{\bm{\psi}\in{H}\setminus\{\bm{0}\}}
    \left\{
    \frac
    {\innerprod{\bm{\phi}}{-L_\mathrm{s}\bm{\phi}}_{\bm{\pi}}
    + 
    \frac{\innerprod{\bm{\psi}}{L_\mathrm{a}\bm{\phi}}^2_{\bm{\pi}}}{\innerprod{\bm{\psi}}{-L_\mathrm{s}\bm{\psi}}_{\bm{\pi}}}
    }
    {\innerprod{\bm{\chi}}{\bm{\phi}}^2_{\bm{\pi}}}
    \right\}.
\end{align}
For the reference rate matrix, detailed balance makes the skew-adjoint part of $L^\mathrm{eq}$ vanish. The expression is therefore independent of $\bm{\psi}$, and the variational formula reduces to
\begin{align}
    \frac{1}{\tau_\mathrm{eq}(\bm{\chi})} 
    &=
    \norm{\bm{\chi}}^2_{\bm{\pi}}\inf_{\bm{\phi}\in{H}\setminus\{\bm{0}\}}
    \left\{
    \frac
    {\innerprod{\bm{\phi}}{-L_\mathrm{s}\bm{\phi}}_{\bm{\pi}}
    }
    {\innerprod{\bm{\chi}}{\bm{\phi}}^2_{\bm{\pi}}}
    \right\}
    \notag\\
    &=
    \norm{\bm{\chi}}^2_{\bm{\pi}}
    \frac
    {1
    }
    {\innerprod{L^+_\mathrm{s}\bm{\chi}}{-L_\mathrm{s}L^+_\mathrm{s}\bm{\chi}}_{\bm{\pi}}}\nonumber\\
    &= \norm{\bm{\chi}}^2_{\bm{\pi}}
    \frac
    {\innerprod{L^+_\mathrm{s}\bm{\chi}}{-L_\mathrm{s}L^+_\mathrm{s}\bm{\chi}}_{\bm{\pi}}
    }
    {\innerprod{\bm{\chi}}{L^+_\mathrm{s}\bm{\chi}}^2_{\bm{\pi}}},
\end{align}
where the infimum is achieved by $\bm{\phi} \propto L^+_\mathrm{s}\bm{\chi}$ because this condition is the equality condition of the Cauchy--Schwarz inequality $\innerprod{\bm{\phi}}{-L_\mathrm{s}\bm{\phi}}_{\bm{\pi}} \innerprod{L^+_\mathrm{s}\bm{\chi}}{-L_\mathrm{s}L^+_\mathrm{s}\bm{\chi}}_{\bm{\pi}} \geq \innerprod{\bm{\phi}}{-L_\mathrm{s}L^+_\mathrm{s}\bm{\chi}}_{\bm{\pi}}^2 = \innerprod{\bm{\chi}}{\bm{\phi}}^2_{\bm{\pi}}$. In the last equality, we  used $\innerprod{L^+_\mathrm{s}\bm{\chi}}{-L_\mathrm{s}L^+_\mathrm{s}\bm{\chi}}_{\bm{\pi}}= -\innerprod{\bm{\chi}}{L^+_\mathrm{s}L_\mathrm{s}L^+_\mathrm{s}\bm{\chi}}_{\bm{\pi}}= -\innerprod{\bm{\chi}}{L^+_\mathrm{s}\bm{\chi}}_{\bm{\pi}}$.

Therefore, we can evaluate the difference $1/\tau_\mathrm{st}(\bm{\chi}) - 1/\tau_\mathrm{eq}(\bm{\chi})$ as follows:
\begin{align}
    &\frac{1}{\tau_\mathrm{st}(\bm{\chi})} 
    - \frac{1}{\tau_\mathrm{eq}(\bm{\chi})}\notag\\
    &=
    \norm{\bm{\chi}}^2_{\bm{\pi}}\inf_{\bm{\phi}\in{H}\setminus\{\bm{0}\}}
    \sup_{\bm{\psi}\in{H}\setminus\{\bm{0}\}}
    \left\{
    \frac
    {\innerprod{\bm{\phi}}{-L_\mathrm{s}\bm{\phi}}_{\bm{\pi}}
    + 
    \frac{\innerprod{\bm{\psi}}{L_\mathrm{a}\bm{\phi}}^2_{\bm{\pi}}}{\innerprod{\bm{\psi}}{-L_\mathrm{s}\bm{\psi}}_{\bm{\pi}}}
    }
    {\innerprod{\bm{\chi}}{\bm{\phi}}^2_{\bm{\pi}}}
    \right\}\notag\\
    &\quad-
    \norm{\bm{\chi}}^2_{\bm{\pi}}
    \frac
    {\innerprod{L^+_\mathrm{s}\bm{\chi}}{-L_\mathrm{s}L^+_\mathrm{s}\bm{\chi}}_{\bm{\pi}}
    }
    {\innerprod{\bm{\chi}}{L^+_\mathrm{s}\bm{\chi}}^2_{\bm{\pi}}}
    \notag\\
    &\leq
    \norm{\bm{\chi}}^2_{\bm{\pi}}
    \sup_{\bm{\psi}\in{H}\setminus\{\bm{0}\}}
    \left\{
    \frac
    {\innerprod{L^+_\mathrm{s}\bm{\chi}}{-L_\mathrm{s}L^+_\mathrm{s}\bm{\chi}}_{\bm{\pi}}
    + 
    \frac{\innerprod{\bm{\psi}}{L_\mathrm{a}L^+_\mathrm{s}\bm{\chi}}^2_{\bm{\pi}}}{\innerprod{\bm{\psi}}{-L_\mathrm{s}\bm{\psi}}_{\bm{\pi}}}
    }
    {\innerprod{\bm{\chi}}{L^+_\mathrm{s}\bm{\chi}}^2_{\bm{\pi}}}
    \right\} \notag\\
    &\quad
    -\norm{\bm{\chi}}^2_{\bm{\pi}}
    \frac
    {\innerprod{L^+_\mathrm{s}\bm{\chi}}{-L_\mathrm{s}L^+_\mathrm{s}\bm{\chi}}_{\bm{\pi}}
    }
    {\innerprod{\bm{\chi}}{L^+_\mathrm{s}\bm{\chi}}^2_{\bm{\pi}}}
    \notag\\
    &=
    \frac{\norm{\bm{\chi}}^2_{\bm{\pi}}}{\innerprod{\bm{\chi}}{L^+_\mathrm{s}\bm{\chi}}^2_{\bm{\pi}}}\sup_{\bm{\psi}\in{H}\setminus\{\bm{0}\}}
    \frac{\innerprod{\bm{\psi}}{L_\mathrm{a}L^+_\mathrm{s}\bm{\chi}}^2_{\bm{\pi}}}{\innerprod{\bm{\psi}}{-L_\mathrm{s}\bm{\psi}}_{\bm{\pi}}}.
\end{align}
In the second line, we substituted $\bm{\phi} = L^+_\mathrm{s}\bm{\chi}$ into the variational formula to obtain the inequality.
Notice that the relation $\innerprod{L^+_\mathrm{s}\bm{\chi}}{-L_\mathrm{s}L^+_\mathrm{s}\bm{\chi}}_{\bm{\pi}} = \innerprod{\bm{\chi}}{-L^+_\mathrm{s}\bm{\chi}}_{\bm{\pi}}$ allows us to have $\innerprod{\bm{\chi}}{L^+_\mathrm{s}\bm{\chi}}_{\bm{\pi}} = -\norm{\bm{\chi}}^2_{\bm{\pi}}\tau_\mathrm{eq}(\bm{\chi})$. 
Substituting this relation along with the definition of $F(\bm{\phi}, \bm{\psi})$ into the last line, we arrive at the desired inequality [Eq.~\eqref{eq:bound_incremental}].

\section{Proof of Eq.~\eqref{eq:bound_F}}
\label{app:proof_bound_F}
We prove Eq.~\eqref{eq:bound_F} in four steps.

First, recalling the last paragraph in Appendix~\ref{app:proof_variational}, we have
\begin{align}
    \sup_{\bm{\psi}\in{H}\setminus\{\bm{0}\}} F(\bm{\phi}, \bm{\psi}) 
    &= \innerprod{L_\mathrm{a}\bm{\phi}}{-L^+_\mathrm{s}L_\mathrm{a}\bm{\phi}}_{\bm{\pi}} \notag\\
    &\leq 
    -\frac{1}{\lambda^{\mathrm{eq}}_2}\norm{L_\mathrm{a}\bm{\phi}}^2_{\bm{\pi}}\notag\\
    &= \tau^\mathrm{int}_\mathrm{eq}\norm{L_\mathrm{a}\bm{\phi}}^2_{\bm{\pi}}. \label{eq:first_inequality}
\end{align}
Here, $\lambda^{\mathrm{eq}}_2<0$ is the second largest eigenvalue of $R^\mathrm{eq}$. Because $-1/\lambda_2^{\rm eq}$ is the largest eigenvalue of $-L^+_\mathrm{s}$, the inequality in Eq.~\eqref{eq:first_inequality} is obtained. Using Eq.~\eqref{eq:eigenvalue_normal} for the case $L=L^\mathrm{eq}$, $\tau^\mathrm{int}_\mathrm{eq}$ is calculated as $\tau^\mathrm{int}_\mathrm{eq}= \max_{i\in\{2, \ldots, N\}}\mathrm{Re}(-1/\lambda_i^{\rm eq}) = -1/\lambda_2^{\rm eq}$.

Second, we establish
\begin{align}
    \norm{L_\mathrm{a}\bm{\phi}}^2_{\bm{\pi}} \leq \frac{1}{2}\mathrm{tr}(L^*_\mathrm{a}L_\mathrm{a})\norm{\bm{\phi}}^2_{\bm{\pi}}, \label{eq:second_inequality} 
\end{align}
where $\mathrm{tr}$ denotes the trace.
Since $\bm{\phi}$ and $L_\mathrm{a}$  are real and $L^*_\mathrm{a} = -L_\mathrm{a}$, we have  $\innerprod{\bm{\phi}}{L_\mathrm{a}\bm{\phi}}_{\bm{\pi}} = \innerprod{L^*_\mathrm{a}\bm{\phi}}{\bm{\phi}}_{\bm{\pi}} = -\innerprod{L_\mathrm{a}\bm{\phi}}{\bm{\phi}}_{\bm{\pi}} = -\innerprod{\bm{\phi}}{L_\mathrm{a}\bm{\phi}}_{\bm{\pi}}$, and hence $\innerprod{\bm{\phi}}{L_\mathrm{a}\bm{\phi}}_{\bm{\pi}} = 0$.
Therefore, we can construct an orthonormal basis $\{\bm{e}_1, \bm{e}_2, \ldots, \bm{e}_N\}$ of $\mathbb{R}^N$ with respect to $\innerprod{\cdot}{\cdot}_{\bm{\pi}}$ such that $\bm{e}_1 = \bm{\phi}$ and $\bm{e}_2 = L_\mathrm{a}\bm{\phi}/\norm{L_\mathrm{a}\bm{\phi}}_{\bm{\pi}}$. 
Note that we assumed $\norm{\bm{\phi}}_{\bm{\pi}} = 1$ and $L_\mathrm{a}\bm{\phi}\neq \bm{0}$ without loss of generality.
The Cauchy--Schwarz inequality leads to $\norm{L_\mathrm{a}\bm{e}_2}^2_{\bm{\pi}} = \norm{L_\mathrm{a}\bm{e}_2}^2_{\bm{\pi}}\norm{\bm{\phi}}^2_{\bm{\pi}} \geq \innerprod{\bm{\phi}}{L_\mathrm{a}\bm{e}_2}^2_{\bm{\pi}} = \norm{L_\mathrm{a}\bm{\phi}}^2_{\bm{\pi}}$.
Consequently, the trace is evaluated as
\begin{align}
    \mathrm{tr}(L^*_\mathrm{a}L_\mathrm{a}) &= \sum^N_{i=1}\norm{L_\mathrm{a}\bm{e}_i}^2_{\bm{\pi}} \notag\\
    &\geq \norm{L_\mathrm{a}\bm{e}_1}^2_{\bm{\pi}} + \norm{L_\mathrm{a}\bm{e}_2}^2_{\bm{\pi}} \notag\\
    &\geq 2\norm{L_\mathrm{a}\bm{\phi}}^2_{\bm{\pi}}.
\end{align}
Restoring the normalization of $\bm{\phi}$ leads to Eq.~\eqref{eq:second_inequality}.

Third, we show
\begin{align}
    \mathrm{tr}(L^*_\mathrm{a}L_\mathrm{a}) \leq \frac{1}{2}\kappa_\mathrm{eq}\sum_{i, j: i\neq j}\sum_\nu\frac{(R^{(\nu)}_{ji}\pi_i - R^{(\nu)}_{ij}\pi_j)^2}{R^{(\nu)}_{ji}\pi_i + R^{(\nu)}_{ij}\pi_j} \label{eq:third_inequality}
\end{align}
by direct calculation.
Here, it is understood that the summation $\sum_{i\neq j}$ runs over all pairs $(i, j) \in \{1, \ldots, N\}^2$ with $i \neq j$ for which $R^{(\nu)}_{ji} > 0$ ($R^{(\nu)}_{ij} > 0$).
Using $L_\mathrm{a} = (R^\top - \Pi(\bm{\pi})^{-1}R\Pi(\bm{\pi}))/2$ and $L^*_\mathrm{a} = -L_\mathrm{a}$, we obtain
\begin{align}
    L^*_\mathrm{a}L_\mathrm{a} = -\frac{1}{4}(R^\top - \Pi^{-1}(\bm{\pi})R\Pi(\bm{\pi}))^2.
\end{align}
Thus we have
\begin{align}
    &\mathrm{tr}(L^*_\mathrm{a}L_\mathrm{a}) \notag\\
    &= \frac{1}{4}\sum^N_{i, j=1}\frac{1}{\pi_i\pi_j}(R_{ji}\pi_i - R_{ij}\pi_j)^2 \notag\\
    &= \frac{1}{4}\sum_{i, j: i\neq j}\frac{R_{ji}\pi_i + R_{ij}\pi_j}{\pi_i\pi_j}\frac{(R_{ji}\pi_i - R_{ij}\pi_j)^2}{R_{ji}\pi_i + R_{ij}\pi_j}.
\end{align}
Here, the condition $L_\mathrm{s} = L^\mathrm{eq}$ implies $R_{ji}\pi_i + R_{ij}\pi_j = R^{\mathrm{eq}}_{ji}\pi_i + R^{\mathrm{eq}}_{ij}\pi_j$ for all $i, j\in\{1, \ldots, N\}$.
Therefore, the definition of the mixing rate $\kappa_\mathrm{eq}$ in Eq.~\eqref{eq:mixing_rate} yields 
\begin{align}
    \mathrm{tr}(L^*_\mathrm{a}L_\mathrm{a})
    \leq \frac{1}{2}\kappa_\mathrm{eq}\sum^N_{i,j:i \neq j}\frac{(R_{ji}\pi_i - R_{ij}\pi_j)^2}{R_{ji}\pi_i + R_{ij}\pi_j}.
\end{align}
Here, applying the Cauchy--Schwarz inequality, we have
\begin{align}
    &\left(\sum_\nu \frac{(R^{(\nu)}_{ji}\pi_i - R^{(\nu)}_{ij}\pi_j)^2}{R^{(\nu)}_{ji}\pi_i + R^{(\nu)}_{ij}\pi_j}\right)\sum_\nu (R^{(\nu)}_{ji}\pi_i + R^{(\nu)}_{ij}\pi_j) \notag\\
    &\geq \left(\sum_\nu (R^{(\nu)}_{ji}\pi_i - R^{(\nu)}_{ij}\pi_j)\right)^2,
\end{align}
and dividing both sides by $\sum_\nu (R^{(\nu)}_{ji}\pi_i + R^{(\nu)}_{ij}\pi_j)$, we obtain
\begin{align}
    \frac{(R_{ji}\pi_i - R_{ij}\pi_j)^2}{R_{ji}\pi_i + R_{ij}\pi_j} 
    &= \frac{(\sum_{\nu}(R^{(\nu)}_{ji}\pi_i - R^{(\nu)}_{ij}\pi_j))^2}{\sum_\nu(R^{(\nu)}_{ji}\pi_i + R^{(\nu)}_{ij}\pi_j)} \notag\\
    &\leq \sum_\nu\frac{(R^{(\nu)}_{ji}\pi_i - R^{(\nu)}_{ij}\pi_j)^2}{R^{(\nu)}_{ji}\pi_i + R^{(\nu)}_{ij}\pi_j}.
\end{align}
Combining these inequalities shows Eq.~\eqref{eq:third_inequality}.

Fourth, we derive
\begin{align}
    \sum_{i, j: i\neq j}\sum_\nu\frac{(R^{(\nu)}_{ji}\pi_i - R^{(\nu)}_{ij}\pi_j)^2}{R^{(\nu)}_{ji}\pi_i + R^{(\nu)}_{ij}\pi_j} \leq \dot{\Sigma}_\mathrm{st} \label{eq:fourth_inequality}
\end{align}
and finalize the proof.
For $x>0$ and $y>0$, the inequality $(x - y)/(\ln x -\ln y) \leq (x + y)/2$ holds.
Applying this inequality to $x = R^{(\nu)}_{ji}\pi_i$ and $y = R^{(\nu)}_{ij}\pi_j$ gives 
\begin{align}
    &\sum_{i, j: i\neq j}\sum_\nu\frac{(R^{(\nu)}_{ji}\pi_i - R^{(\nu)}_{ij}\pi_j)^2}{R^{(\nu)}_{ji}\pi_i + R^{(\nu)}_{ij}\pi_j} \notag\\
    &\leq \frac12\sum_{i, j: i\neq j}\sum_\nu(R^{(\nu)}_{ji}\pi_i - R^{(\nu)}_{ij}\pi_j)(\ln (R^{(\nu)}_{ji}\pi_i) - \ln (R^{(\nu)}_{ij}\pi_j)) \notag\\
    &= \frac12\sum_{i, j: i \neq j}\sum_\nu(R^{(\nu)}_{ji}\pi_i - R^{(\nu)}_{ij}\pi_j)(s^{(\nu)}_{ji} + \ln(\pi_i/\pi_j)) \notag\\
    &= \dot{\Sigma}_\mathrm{st}.
\end{align}
For the final equality, we used the condition of the steady-state distribution:
\begin{align}
    &\sum_{i, j: i \neq j}\sum_\nu(R^{(\nu)}_{ji}\pi_i - R^{(\nu)}_{ij}\pi_j)\ln(\pi_i/\pi_j) \notag\\
    &= 2\sum^N_{i=1} \ln\pi_i\sum^N_{j=1}(R_{ji}\pi_i - R_{ij}\pi_j) = 0.
\end{align}
Combining Eqs.~\eqref{eq:first_inequality}, \eqref{eq:second_inequality}, \eqref{eq:third_inequality}, and~\eqref{eq:fourth_inequality}, we arrive at
\begin{align}
    \sup_{\bm{\psi}\in{H}\setminus\{\bm{0}\}} F(\bm{\phi}, \bm{\psi}) \leq \frac{1}{4}\kappa_\mathrm{eq}\norm{\bm{\phi}}^2_{\bm{\pi}}\tau^\mathrm{int}_\mathrm{eq}\dot{\Sigma}_\mathrm{st}.
    \label{appendixGineq}
\end{align}
For $\bm{\phi}\in{H}\setminus\{\bm{0}\}$, we obtain
\begin{align}
    (-\lambda_2^\mathrm{eq})\norm{\bm{\phi}}^2_{\bm{\pi}} 
    &\leq \innerprod{\bm{\phi}}{-L_\mathrm{s}\bm{\phi}}_{\bm{\pi}},
\end{align}
because $-\lambda_2^{\rm eq}$ is the smallest nonzero eigenvalue of $-L_\mathrm{s}$ restricted to the subspace spanned by the eigenvectors corresponding to nonzero eigenvalues ${H}\setminus\{\bm{0}\}$. Substituting this inequality with $\tau^{\rm int}_\mathrm{eq} = -1/\lambda_2^\mathrm{eq}$ into Eq.~\eqref{appendixGineq} proves Eq.~\eqref{eq:bound_F}.

\section{Proof of Eq.~\eqref{eq:bound_F2}}
\label{app:proof_bound_F2}
We prove Eq.~\eqref{eq:bound_F2} by employing the graph-theoretic description of the Markov jump process.

We begin by introducing several concepts for the proof.
Let $\mathsf{B} \in\mathbb{R}^{N\times|\mathcal{E}|}$ denote the incidence matrix of the graph $\mathcal{G}$, with elements $[\mathsf{B}]_{i, e} \coloneqq \delta_{i\mathrm{t}(e)} -\delta_{i\mathrm{s}(e)}$.
We define the dynamical activity on the directed edge $e = (\nu, i\to j)\in\mathcal{E}^\mathrm{all}$ as $a_e(\bm{\pi}) \coloneqq R^{(\nu)}_{ji}\pi_i + R^{(\nu)}_{ij}\pi_j$.
For convenience, we arrange these activities into a diagonal matrix $\mathsf{A}(\bm{\pi}) \coloneqq \mathrm{diag}(a_{e_1}(\bm{\pi}), \ldots, a_{e_{|\mathcal{E}|}}(\bm{\pi}))\in\mathbb{R}^{|\mathcal{E}|\times|\mathcal{E}|}$ with $\{e_1, \ldots, e_{|\mathcal{E}|}\} = \mathcal{E}$.

We now rewrite $F(\bm{\phi}, \bm{\psi})$ using $\mathsf{B}$ and $\mathsf{A}(\bm{\pi})$.
To this end, we derive the relation $-\Pi(\bm{\pi})L_\mathrm{s} = (1/2)\mathsf{B}\mathsf{A}(\bm{\pi})\mathsf{B}^\top$ as follows.
For an off-diagonal element ($i\neq j$), we have
\begin{align}
    &[-\Pi(\bm{\pi})L_\mathrm{s}]_{ij}\notag\\
    &= -\frac{1}{2}[\Pi(\bm{\pi})R^\top + R\Pi(\bm{\pi})]_{ij} \notag\\
    &= -\frac{1}{2}(R_{ji}\pi_i + R_{ij}\pi_j) \notag\\
    &= -\frac{1}{2}\sum_{e\in\mathcal{E}}a_e(\bm{\pi})(\delta_{i\mathrm{s}(e)}\delta_{j\mathrm{t}(e)} + \delta_{j\mathrm{s}(e)}\delta_{i\mathrm{t}(e)}) \notag\\
    &= \frac{1}{2}\sum_{e\in\mathcal{E}, e'\in\mathcal{E}}(\delta_{i\mathrm{t}(e)} - \delta_{i\mathrm{s}(e)})(a_e(\bm{\pi})\delta_{ee'})(\delta_{j\mathrm{t}(e')} - \delta_{j\mathrm{s}(e')}) \notag\\
    &= \frac{1}{2}[\mathsf{B}\mathsf{A}(\bm{\pi})\mathsf{B}^\top]_{ij}.
\end{align}
On the other hand, for a diagonal element, we have
\begin{align}
    \frac{1}{2}[\mathsf{B}\mathsf{A}(\bm{\pi})\mathsf{B}^\top]_{ii}
    &= \frac{1}{2}\sum_{j: j\neq i}\left(R_{ji}\pi_i+R_{ij}\pi_j\right) \notag\\
    &= -R_{ii}\pi_i \notag\\
    &= [-\Pi(\bm{\pi})L_\mathrm{s}]_{ii},
\end{align}
where we used $\sum_{j: j\neq i}R_{ji} = -R_{ii}$ and $\sum_{j: j\neq i}R_{ij}\pi_j = -R_{ii}\pi_i$ to obtain the second line.
Thus, we confirm $-\Pi(\bm{\pi})L_\mathrm{s} = (1/2)\mathsf{B}\mathsf{A}(\bm{\pi})\mathsf{B}^\top$, which allows us to rewrite $F(\bm{\phi}, \bm{\psi})$ as
\begin{align}
    F(\bm{\phi}, \bm{\psi}) = 
    \frac{\innerprod{\bm{\psi}}{L_\mathrm{a}\bm{\phi}}^2_{\bm{\pi}}}{\innerprod{\bm{\psi}}{-L_\mathrm{s}\bm{\psi}}_{\bm{\pi}}} 
    =
    2
    \frac{((\mathsf{B}^\top\bm{\psi})^\top\mathsf{A}(\bm{\pi})\bm{f}')^2}{(\mathsf{B}^\top\bm{\psi})^\top\mathsf{A}(\bm{\pi})\mathsf{B}^\top\bm{\psi}}, \label{eq:projective_variational} 
\end{align}
where $\bm{f}'\in\mathbb{R}^{|\mathcal{E}|}$ is any vector satisfying $\mathsf{B}\mathsf{A}(\bm{\pi})\bm{f}' = \Pi(\bm{\pi})L_\mathrm{a}\bm{\phi}$.
While such a vector $\bm{f}'$ always exists, it is not necessarily unique.
If the underlying undirected graph of $\mathcal{G}$ is a tree, then $\ker(\mathsf{B}\mathsf{A}(\bm{\pi})) = \{\bm{0}\}$ and $\bm{f}'$ is unique.
On the other hand, if this undirected graph contains at least one cycle, then $\dim\ker(\mathsf{B}\mathsf{A}(\bm{\pi})) \geq 1$, and $\bm{f}'$ is determined only up to an element of $\ker(\mathsf{B}\mathsf{A}(\bm{\pi}))$~\cite{schnakenberg1976network}.
In the following steps, we explicitly construct a vector satisfying this constraint to relate $F(\bm{\phi}, \bm{\psi})$ to the EPR.

To construct a particular solution for $\bm{f}'$ satisfying $\mathsf{B}\mathsf{A}(\bm{\pi})\bm{f}' = \Pi(\bm{\pi})L_\mathrm{a}\bm{\phi}$, we introduce the vector
\begin{align}
    \bm{f}_{\bm{\phi}} \coloneqq -\frac{1}{2}\mathsf{A}(\bm{\pi})^{-1}\mathsf{J}(\bm{\pi})\mathsf{B}_+^\top\bm{\phi},
\end{align}
where $\mathsf{J}(\bm{\pi}) \coloneqq \mathrm{diag}(j_{e_1}(\bm{\pi}), \ldots, j_{e_{|\mathcal{E}|}}(\bm{\pi}))$ is the diagonal matrix of the probability currents.
Explicitly, the $e$th component of this vector reads
\begin{align}
    [\bm{f}_{\bm{\phi}}]_e = -\frac{j_e(\bm{\pi})}{a_e(\bm{\pi})}\left(\frac{\phi_{\mathrm{s}(e)} + \phi_{\mathrm{t}(e)}}{2}\right).
\end{align}
We can verify that $\bm{f}_{\bm{\phi}}$ is indeed a solution via direct calculation:
\begin{align}
    [\mathsf{B}\mathsf{A}(\bm{\pi})\bm{f}_{\bm{\phi}}]_i 
    &= -\frac{1}{2}  \sum_{e \in \mathcal{E}}(\delta_{i \mathrm{t}(e)} -\delta_{i \mathrm{s}(e)}) j_e (\phi_{\mathrm{s}(e)} + \phi_{\mathrm{t}(e)}) \notag\\
    &= -\frac{1}{2}\sum_j(R_{ij}\pi_j - R_{ji}\pi_i)(\phi_i + \phi_j) \notag\\
    &= -\frac{1}{2}\sum_j(R_{ij}\pi_j - R_{ji}\pi_i)\phi_j \notag\\
    &= [\Pi(\bm{\pi})L_\mathrm{a}\bm{\phi}]_i.
\end{align}
Here, to obtain the second line, we used the stationarity condition, $\sum_j(R_{ij}\pi_j - R_{ji}\pi_i) = 0$, which eliminates the term proportional to $\phi_i$.
Because $\bm{f}_{\bm{\phi}}$ is a particular solution, any  solution $\bm{f}'$ can be decomposed as $\bm{f}' = \bm{f}_{\bm{\phi}} - \bm{f}_\perp$, where $\bm{f}_\perp \in\mathrm{ker}(\mathsf{B}\mathsf{A}(\bm{\pi}))$ is an arbitrary vector.

Substituting the particular solution $\bm{f}' = \bm{f}_{\bm{\phi}}$ into Eq.~\eqref{eq:projective_variational}, we can express the supremum of $F(\bm{\phi}, \bm{\psi})$ as an infimum:
\begin{align}
    &\sup_{\bm{\psi}\in{H}\setminus\{\bm{0}\}} F(\bm{\phi}, \bm{\psi}) \notag\\
    &= 2 \sup_{\bm{\psi}\in{H}\setminus\{\bm{0}\}} \frac{((\mathsf{B}^\top\bm{\psi})^\top\mathsf{A}(\bm{\pi})\bm{f}_{\bm{\phi}})^2}{(\mathsf{B}^\top\bm{\psi})^\top\mathsf{A}(\bm{\pi})\mathsf{B}^\top\bm{\psi}} \notag\\
    &= 2 \inf_{\bm{f}_\perp\in\mathrm{ker}(\mathsf{B}\mathsf{A}(\bm{\pi}))} (\bm{f}_{\bm{\phi}} - \bm{f}_\perp)^\top \mathsf{A}(\bm{\pi})(\bm{f}_{\bm{\phi}} - \bm{f}_\perp). \label{eq:projection}
\end{align}
To prove this equality, we orthogonally decompose $\bm{f}_{\bm{\phi}}$ with respect to the weight matrix $\mathsf{A}(\bm{\pi})$ as $\bm{f}_{\bm{\phi}} = \bm{f}_\parallel + \bm{f}^\star_\perp$, with $\bm{f}_\parallel \in \mathrm{im}(\mathsf{B}^\top)$ and $\bm{f}^\star_\perp \in \mathrm{ker}(\mathsf{B}\mathsf{A}(\bm{\pi}))$.
Note that $\bm{f}_\parallel$ satisfies $\bm{f}_\parallel^\top \mathsf{A}(\bm{\pi})\bm{f}_\perp = 0$ for any $\bm{f}_\perp\in\mathrm{ker}(\mathsf{B}\mathsf{A}(\bm{\pi}))$.
Thus, restricting the infimum to $\bm{f}_\perp\in\mathrm{ker}(\mathsf{B}\mathsf{A}(\bm{\pi}))$, the second line evaluates as follows:
\begin{align}
    &\inf_{\bm{f}_\perp} (\bm{f}_{\bm{\phi}} - \bm{f}_\perp)^\top \mathsf{A}(\bm{\pi})(\bm{f}_{\bm{\phi}} - \bm{f}_\perp) \notag\\
    &= \inf_{\bm{f}_\perp} \left( \bm{f}_\parallel^\top \mathsf{A}(\bm{\pi})\bm{f}_\parallel + (\bm{f}^\star_\perp - \bm{f}_\perp)^\top \mathsf{A}(\bm{\pi})(\bm{f}^\star_\perp - \bm{f}_\perp) \right) \notag\\
    &= \bm{f}_\parallel^\top \mathsf{A}(\bm{\pi})\bm{f}_\parallel, \label{eq:projection2}
\end{align}
where the infimum is achieved at $\bm{f}_\perp = \bm{f}^\star_\perp$.
Furthermore, using the relation $\mathsf{B}\mathsf{A}(\bm{\pi})\bm{f}_{\bm{\phi}} = \mathsf{B}\mathsf{A}(\bm{\pi})(\bm{f}_\parallel + \bm{f}^\star_\perp) = \mathsf{B}\mathsf{A}(\bm{\pi})\bm{f}_\parallel$, we can rewrite the supremum as
\begin{align}
    &\sup_{\bm{\psi}\in{H}\setminus\{\bm{0}\}} \frac{((\mathsf{B}^\top\bm{\psi})^\top\mathsf{A}(\bm{\pi})\bm{f}_{\bm{\phi}})^2}{(\mathsf{B}^\top\bm{\psi})^\top\mathsf{A}(\bm{\pi})\mathsf{B}^\top\bm{\psi}} \notag\\
    &= \sup_{\bm{\psi}\in{H}\setminus\{\bm{0}\}} \frac{((\mathsf{B}^\top\bm{\psi})^\top\mathsf{A}(\bm{\pi})\bm{f}_\parallel)^2}{(\mathsf{B}^\top\bm{\psi})^\top\mathsf{A}(\bm{\pi})\mathsf{B}^\top\bm{\psi}} \notag\\
    &= \bm{f}_\parallel^\top \mathsf{A}(\bm{\pi})\bm{f}_\parallel. \label{eq:projection3}
\end{align}
The last equality follows from the Cauchy--Schwarz inequality. 
Combining Eqs.~\eqref{eq:projection2} and~\eqref{eq:projection3} yields Eq.~\eqref{eq:projection}.

Based on the minimization problem in Eq.~\eqref{eq:projection}, we now complete the proof.
To this end, we choose a specific orthogonal vector $\bm{f}_\perp = -c\mathsf{A}(\bm{\pi})^{-1}\bm{j}(\bm{\pi})$, where $c\in\mathbb{R}$ is an arbitrary constant and the vector $\bm{j}(\bm{\pi}) \in\mathbb{R}^{|\mathcal{E}|}$ has components $[\bm{j}(\bm{\pi})]_e = j_e(\bm{\pi})$.
The condition $\bm{f}_\perp \in\mathrm{ker}(\mathsf{B}\mathsf{A}(\bm{\pi}))$ is guaranteed by the current conservation law in the steady state, $\mathsf{B}\bm{j}(\bm{\pi}) = \bm{0}$.
This choice allows us to obtain the upper bound
\begin{align}
    &\sup_{\bm{\psi}\in{H}\setminus\{\bm{0}\}}F(\bm{\phi}, \bm{\psi}) \notag\\
    &\leq 
    2\inf_{c\in\mathbb{R}}(\bm{f}_{\bm{\phi}} + c\mathsf{A}(\bm{\pi})^{-1}\bm{j}(\bm{\pi}))^\top \mathsf{A}(\bm{\pi})(\bm{f}_{\bm{\phi}} + c\mathsf{A}(\bm{\pi})^{-1}\bm{j}(\bm{\pi})) \notag\\
    &= 2\inf_{c\in\mathbb{R}}\sum_{e\in\mathcal{E}}\frac{j_e(\bm{\pi})^2}{a_e(\bm{\pi})}\left(\frac{\phi_{\mathrm{s}(e)} + \phi_{\mathrm{t}(e)}}{2} - c\right)^2. \label{eq:upper_bound}
\end{align}
Here, the inequality follows from restricting the infimum to functions of the form $\bm{f}_\perp = -c\mathsf{A}(\bm{\pi})^{-1}\bm{j}(\bm{\pi})$.

We now complete the proof. Hereafter, we exclude the case where the system satisfies detailed balance, as it trivially yields $\dot{\Sigma}_\mathrm{st} = 0$.
To relate the last term of Eq.~\eqref{eq:upper_bound} to the EPR, we introduce the edgewise Onsager coefficient~\cite{yoshimura2023housekeeping} as
\begin{align}
    l_e(\bm{\pi}) \coloneqq
    \begin{cases}
        j_e(\bm{\pi})/f_e(\bm{\pi}) & \text{if } f_e(\bm{\pi}) \neq 0,\\
        a_e(\bm{\pi})/2 & \text{otherwise}
    \end{cases}
\end{align}
for $e\in\mathcal{E}$.
By definition, the EPR can be written as $\dot{\Sigma}_\mathrm{st} = \sum_{e\in\mathcal{E}}j_e(\bm{\pi})^2 l_e(\bm{\pi})^{-1}$.
Using the inequality $(x - y)/(\ln x -\ln y) \leq (x + y)/2$ for $x>0$ and $y > 0$, we find that the edgewise Onsager coefficient satisfies $2l_e(\bm{\pi})\leq a_e(\bm{\pi})$.
Substituting this inequality into Eq.~\eqref{eq:upper_bound} yields
\begin{align}
    \sup_{\bm{\psi}\in{H}\setminus\{\bm{0}\}}F(\bm{\phi}, \bm{\psi}) 
    &\leq \inf_{c\in\mathbb{R}}\sum_{e\in\mathcal{E}}\frac{j_e(\bm{\pi})^2}{l_e(\bm{\pi})}\left(\frac{\phi_{\mathrm{s}(e)} + \phi_{\mathrm{t}(e)}}{2} - c\right)^2 \notag\\
    &=
    \dot{\Sigma}_\mathrm{st}\inf_{c\in\mathbb{R}}\sum_{e\in\mathcal{E}}q_e\left(\frac{\phi_{\mathrm{s}(e)} + \phi_{\mathrm{t}(e)}}{2} - c\right)^2,
\end{align}
where we recall the probability distribution $q_e = j_e(\bm{\pi})^2 l_e(\bm{\pi})^{-1} / \dot{\Sigma}_\mathrm{st}$ over $\mathcal{E}$.
Since the infimum over $c\in\mathbb{R}$ is achieved by the weighted average $c^\star \coloneqq \sum_{e\in\mathcal{E}}q_e(\phi_{\mathrm{s}(e)} + \phi_{\mathrm{t}(e)})/2$, we arrive at the desired bound:
\begin{align}
\sup_{\bm{\psi}\in{H}\setminus\{\bm{0}\}}F(\bm{\phi}, \bm{\psi}) 
    &\leq
    \dot{\Sigma}_\mathrm{st}\sum_{e\in\mathcal{E}}q_e\left(\frac{\phi_{\mathrm{s}(e)} + \phi_{\mathrm{t}(e)}}{2} - c^\star\right)^2 \notag\\
    &= \dot{\Sigma}_\mathrm{st}\mathrm{Var}_\mathrm{EPR}\left(\frac{1}{2}\mathsf{B}_+^\top\bm{\phi}\right).
\end{align}

\section{Supplemental information for the example}
\label{app:supplemental_information}
Here, we provide detailed calculations for the unicyclic four-state model.

First, we give the self-adjoint part $L_\mathrm{s}$ and the skew-adjoint part $L_\mathrm{a}$:
\begin{align}
    L_\mathrm{s} &=
    2\Gamma_0
    \begin{pmatrix}
        -(1+{r}) & 1 & 0 & {r} \\
        1 & -(1+{r}) & {r} & 0 \\
        0 & {r} & -(1+{r}) & 1 \\
        {r} & 0 & 1 & -(1+{r})
    \end{pmatrix}, \\
    L_\mathrm{a} &=
    2\Gamma_0 \tanh(\mathcal{F}_\mathrm{s}/8)
    \begin{pmatrix}
        0 & 1 & 0 & -1 \\
        -1 & 0 & 1 & 0 \\
        0 & -1 & 0 & 1 \\
        1 & 0 & -1 & 0
    \end{pmatrix}.
\end{align}
Note that $L_\mathrm{s}$ is independent of $\mathcal{F}$, yielding $(L_\mathrm{s})^\top = R^\mathrm{eq}$ for any $\mathcal{F} \geq 0$. On the other hand, $L_\mathrm{a}$ vanishes when $\mathcal{F}=\mathcal{F}_\mathrm{f}=\mathcal{F}_\mathrm{s} = 0$, which is consistent with the detailed balance condition.

Second, we derive the equilibrium mixing rate.
Using $\pi_i = 1/4$ for all $i\in\{1, 2, 3, 4\}$ and $R^\mathrm{eq}_{ji} = [L_\mathrm{s}]_{ij}$, we have
\begin{align}
    \frac{R^\mathrm{eq}_{ji}\pi_i + R^\mathrm{eq}_{ij}\pi_j}{2\pi_i\pi_j} =
    \begin{cases}
        8\Gamma_0 & \text{if } (i\to j)\in\mathcal{E}_\mathrm{s},\\
        8{r}\Gamma_0 & \text{if } (i\to j)\in\mathcal{E}_\mathrm{f}.
    \end{cases}
\end{align}
Since the left-hand side is symmetric with respect to $i$ and $j$, we obtain $\kappa_\mathrm{eq} = 8{r}\Gamma_0$.

Third, we calculate the EPR.
For $e\in\mathcal{E}_\mathrm{s}$, the thermodynamic force reads
\begin{align}
    f_e(\bm{\pi}) = \ln\left(\frac{2\Gamma_0 e^{\mathcal{F}_\mathrm{s}/8}}{\cosh(\mathcal{F}_\mathrm{s}/8)}\right) - \ln\left(\frac{2\Gamma_0 e^{-\mathcal{F}_\mathrm{s}/8}}{\cosh(\mathcal{F}_\mathrm{s}/8)}\right)
    = \frac{\mathcal{F}_\mathrm{s}}{4}.
\end{align}
In the same manner, for $e\in\mathcal{E}_\mathrm{f}$, we have
\begin{align}
    f_e(\bm{\pi}) = \ln\left(\frac{2{r}\Gamma_0 e^{\mathcal{F}_\mathrm{f}/8}}{\cosh(\mathcal{F}_\mathrm{f}/8)}\right) - \ln\left(\frac{2{r}\Gamma_0 e^{-\mathcal{F}_\mathrm{f}/8}}{\cosh(\mathcal{F}_\mathrm{f}/8)}\right)
    = \frac{\mathcal{F}_\mathrm{f}}{4}.
\end{align}
Combining these relations with $j_e(\bm{\pi}) = \Gamma_0\tanh(\mathcal{F}_\mathrm{s}/8)$ for all $e\in\mathcal{E}$ leads to the analytical expression for the EPR:
\begin{align}
    \dot{\Sigma}_\mathrm{st} &= \sum_{e\in\mathcal{E}}j_e(\bm{\pi})f_e(\bm{\pi}) \notag\\
    &= \sum_{e\in\mathcal{E}_\mathrm{s}}j_e(\bm{\pi})f_e(\bm{\pi}) + \sum_{e\in\mathcal{E}_\mathrm{f}}j_e(\bm{\pi})f_e(\bm{\pi}) \notag\\
    &= \Gamma_0\frac{\mathcal{F}_\mathrm{s} + \mathcal{F}_\mathrm{f}}{2}\tanh(\mathcal{F}_\mathrm{s}/8) \notag\\
    &= \Gamma_0\mathcal{F}\tanh(\mathcal{F}_\mathrm{s}/8).
\end{align}

\subsection{Uniform system}
\label{app:uniform_system}
We refer to the uniform systems with ${r} = 1$.

First, the self-adjoint part $L_\mathrm{s}$ and the skew-adjoint part $L_\mathrm{a}$ read
\begin{align}
    L_\mathrm{s} &=
    2\Gamma_0
    \begin{pmatrix}
        -2 & 1 & 0 & 1 \\
        1 & -2 & 1 & 0 \\
        0 & 1 & -2 & 1 \\
        1 & 0 & 1 & -2
    \end{pmatrix}, \\
    L_\mathrm{a} &=
    2\Gamma_0 \tanh({\mathcal{F}}/{8})
    \begin{pmatrix}
        0 & 1 & 0 & -1 \\
        -1 & 0 & 1 & 0 \\
        0 & -1 & 0 & 1 \\
        1 & 0 & -1 & 0
    \end{pmatrix}.
\end{align}
A direct calculation verifies that $L_\mathrm{s}L_\mathrm{a} = L_\mathrm{a}L_\mathrm{s}$, which implies the normality of $L$, i.e., $LL^\top = L^\top L$.

Second, the left eigenvectors of $L$ are given by
\begin{align}
    \bm{u}_1 &= \frac{1}{2}(1, 1, 1, 1)^\top, \\
    \bm{u}_2 &= \frac{1}{2}(1, -\mathrm{i}, -1, \mathrm{i})^\top, \\
    \bm{u}_3 &= \frac{1}{2}(1, \mathrm{i}, -1, -\mathrm{i})^\top, \\
    \bm{u}_4 &= \frac{1}{2}(1, -1, 1, -1)^\top,
\end{align}
where $\bm{u}_i$ corresponds to the eigenvalue $\lambda_i$. Note that the right eigenvectors $\{\bm{v}_1, \bm{v}_2, \bm{v}_3, \bm{v}_4\}$ can be chosen such that $\bm{v}_i = \bm{u}_i$.
The vectors satisfy $\bm{u}^\dag_iL = \lambda_i\bm{u}^\dag_i$ and $L\bm{v}_i = \lambda_i\bm{v}_i$.

Third, we derive Eq.~\eqref{eq:normalized_autocovariance} directly from the eigendecomposition of $L$.
For $\bm{\chi} = (1, 0, -1, 0)^\top$, we have $\bm{u}^\dag_1\bm{\chi} = 0$, $\bm{u}^\dag_2\bm{\chi} = 1$, $\bm{u}^\dag_3\bm{\chi} = 1$, and $\bm{u}^\dag_4\bm{\chi} = 0$.
Substituting these relations and $\Pi(\bm{\pi}) = \mathrm{diag}(1/4, 1/4, 1/4, 1/4)$ into the decomposition $L = \sum_{i=1}^4 \lambda_i \bm{u}_i\bm{u}^\dag_i$ yields
\begin{align}
    &\innerprod{\bm{\chi}}{e^{tL}\bm{\chi}}_{\bm{\pi}} \notag\\
    &= \sum_{i=1}^4 e^{t\lambda_i}\bm{\chi}^\top\Pi(\bm{\pi})\bm{u}_i\bm{u}^\dag_i\bm{\chi} \notag\\
    &= \frac{1}{4}(e^{t\lambda_2} + e^{t\lambda_3}) \notag\\
    &= \frac{1}{4}\left(e^{-4t\Gamma_0(1 + \mathrm{i}\tanh(\mathcal{F}/8))} + e^{-4t\Gamma_0(1 - \mathrm{i}\tanh(\mathcal{F}/8))}\right) \notag\\
    &= \frac{1}{2}e^{-4\Gamma_0t}\cos(4\Gamma_0\tanh(\mathcal{F}/8)t).
\end{align}
Dividing it by the variance $\mathrm{Var}_\mathrm{st}(\bm{\chi}) = \norm{\bm{\chi}}^2_{\bm{\pi}} = 1/2$ leads to Eq.~\eqref{eq:normalized_autocovariance}.

Fourth, let us derive the equality
\begin{align}
    \sup_{\bm{\chi}\in{H}\setminus\{\bm{0}\}}\frac{\tau_\mathrm{eq}(\bm{\chi})}{\tau_\mathrm{st}(\bm{\chi})} - 1 = \tanh^2(\mathcal{F}/8)
\end{align}
by using the eigendecomposition. 
Substituting $\lambda^\mathrm{eq}_2 = \lambda^\mathrm{eq}_3 = -4\Gamma_0$, $\lambda^\mathrm{eq}_4 = -8\Gamma_0$, $\omega_2 = -4\Gamma_0\tanh(\mathcal{F}/8)$, $\omega_3 = 4\Gamma_0\tanh(\mathcal{F}/8)$, and $\omega_4 = 0$ into Eqs.~\eqref{eq:correlation_equilibrium} and~\eqref{eq:correlation_normal} yields
\begin{align}
    \frac{\tau_\mathrm{eq}(\bm{\chi})}{\tau_\mathrm{st}(\bm{\chi})} &= \frac{\sum^4_{i=2}\frac{-1}{\lambda^\mathrm{eq}_i}|\bm{u}^\dag_i\bm{\chi}|^2}{\sum^4_{i=2}\frac{-\lambda^\mathrm{eq}_i}{(\lambda^\mathrm{eq}_i)^2 + \omega^2_i}|\bm{u}^\dag_i\bm{\chi}|^2} \notag\\
    &\leq \max_{i\in\{2, 3, 4\}}\left\{1 + \frac{\omega^2_i}{(\lambda^\mathrm{eq}_i)^2}\right\}\notag\\
    &= 1 + \tanh^2(\mathcal{F}/8).
\end{align}
To obtain the second line, we used the inequality $(\sum_ia_iw_i)/(\sum_ib_iw_i) \leq \max_i (a_i/b_i)$ for $a_i, b_i>0$ and $w_i\geq 0$.
Equality is attained by $\bm{\chi} = \bm{v}_2 + \bm{v_3} = (1,0,-1,0)^\top\in{H}\setminus\{\bm{0}\}$, which proves the desired equality.

%

\end{document}